\documentclass[twocolumn]{aastex7}
\usepackage{multirow}
\usepackage{wasysym}
\usepackage{enumerate}
\usepackage{amssymb} 
\shorttitle{The First JWST Time Domain Monitoring of the ONC}
\shortauthors{Limbach et al. }

\begin{document}


\title{Storms are Brewing in Orion: JWST Reveals Substellar Variability, Flares, Dippers, and Transiting Exomoon Candidates}

\correspondingauthor{Mary Anne Limbach}
\email{mlimbach@umich.edu}

\author[0000-0002-9521-9798]{Mary Anne Limbach}
\email{mlimbach@umich.edu}
\affiliation{Department of Astronomy, University of Michigan, Ann Arbor, MI 48109, USA}

\author[0000-0001-7246-5438]{Andrew Vanderburg}
\email{}
\affiliation{Center for Astrophysics, Harvard \& Smithsonian, 60 Garden Street, Cambridge, MA 02138, USA}

\author[0000-0003-1863-4960]{Matthew De Furio}
\affiliation{Department of Astronomy, The University of Texas at Austin, 2515 Speedway, Stop C1400, Austin, TX 78712, USA}
\email{defurio@utexas.edu}

\author[0009-0008-5864-9415]{Brooke Kotten}
\altaffiliation{NSF Graduate Research Fellow}
\affiliation{Department of Astronomy, University of Michigan, Ann Arbor, MI 48109, USA}
\email[]{bkotten@umich.edu}

\author[orcid=0000-0001-7493-7419]{Melinda Soares-Furtado}
\affiliation{Department of Astronomy,  University of Wisconsin--Madison, 475 N.~Charter St., Madison, WI 53706, USA}
\affiliation{Department of Physics, University of Wisconsin--Madison, 1150 University Avenue Madison, WI 53706, USA}
\affiliation{Wisconsin Center for Origins Research, University of Wisconsin--Madison, 475 N Charter St, Madison, WI 53706, USA}
\email{mmsoares@wisc.edu}

\author[0009-0004-7835-3356]{Matson Garza}
\email{matson.garza@cfa.harvard.edu}
\affiliation{Center for Astrophysics, Harvard \& Smithsonian, 60 Garden Street, Cambridge, MA 02138, USA}

\author[orcid=0009-0000-5553-3291]{Maggie Ju}
\affiliation{Department of Physics, University of Wisconsin--Madison, 1150 University Avenue Madison, WI 53706, USA}
\affiliation{Wisconsin Center for Origins Research, University of Wisconsin--Madison, 475 N Charter St, Madison, WI 53706, USA}
\email{mju22@wisc.edu}

\author[0000-0003-2015-5029]{Allison M. McCarthy}
\affiliation{School of Physics, Trinity College Dublin, The University of Dublin, Dublin 2, Ireland}
\email{}

\author[0000-0003-3008-1975]{Mikayla J. Wilson}\altaffiliation{NSF Graduate Research Fellow}
\affiliation{Department of Astronomy and Astrophysics, University of California, Santa Cruz, Santa Cruz, CA 95064, USA}
\email[]{}

\author[0000-0003-0489-1528]{Johanna M. Vos}
\affiliation{School of Physics, Trinity College Dublin, The University of Dublin, Dublin 2, Ireland}
\email{johanna.vos@tcd.ie}

\author[0000-0001-8943-9148]{Reza Ashtari}
\affiliation{Johns Hopkins APL, 11100 Johns Hopkins Rd, Laurel, MD 20723, USA}
\email{reza.ashtari@jhuapl.edu}

\author[0000-0001-7615-6798]{James G. Rogers}
\affiliation{Institute of Astronomy, University of Cambridge, Madingley Road, Cambridge CB3 0HA, United Kingdom}
\email[]{}

\author[0000-0003-4557-414X]{Kyle Franson}
\affiliation{Department of Astronomy and Astrophysics, University of California, Santa Cruz, Santa Cruz, CA 95064, USA}
\affiliation{Department of Astronomy, University of Michigan, Ann Arbor, MI 48109, USA}
\altaffiliation{NHFP Sagan Fellow}
\email{kfranson@ucsc.edu}

\author[0000-0002-8399-472X]{Madyson G. Barber}
\email{madysonb@live.unc.edu}
\altaffiliation{NSF Graduate Research Fellow}
\affiliation{Department of Physics and Astronomy, The University of North Carolina at Chapel Hill, Chapel Hill, NC 27599-3255, USA}

\author[0000-0003-3980-7808]{Yao Tang}
\affiliation{Department of Astronomy and Astrophysics, University of California, Santa Cruz, Santa Cruz, CA 95064, USA}
\email{}

\author[0000-0001-9811-568X]{Adam Kraus}
\affiliation{Department of Astronomy, The University of Texas at Austin, 2515 Speedway, Stop C1400, Austin, TX 78712, USA}
\email{alk@astro.as.utexas.edu}

\author[0009-0002-2901-8661]{Kaylee Barrera}
\affiliation{Center for Astrophysics, Harvard \& Smithsonian, 60 Garden Street, Cambridge, MA 02138, USA}
\email{kbarrera@fas.harvard.edu}

\author[0000-0001-7255-3251]{Gabriele Cugno}
\affiliation{Department of Astrophysics, University of Z\"urich, Winterthurerstrasse 190, 8057 Z\"urich, Switzerland}
\email{}

\author[0000-0002-0140-4475]{Aster G. Barry-Taylor}
\altaffiliation{Fannie and John Hertz Foundation Fellow}
\affiliation{Department of Astronomy, University of Michigan, Ann Arbor, MI 48109, USA}
\email{agtaylor@umich.edu}

\author[0000-0002-9843-4354]{Jonathan J. Fortney}
\affiliation{Department of Astronomy and Astrophysics, University of California, Santa Cruz, Santa Cruz, CA 95064, USA}
\email{jfortney@ucsc.edu}

\author[0000-0003-3654-1602]{Andrew W. Mann}
\affiliation{Department of Physics and Astronomy, The University of North Carolina at Chapel Hill, Chapel Hill, NC 27599-3255, USA}
\email{awmann@unc.edu} 

\author[0000-0001-6098-3924]{Andrew Skemer}
\affiliation{Department of Astronomy and Astrophysics, University of California, Santa Cruz, Santa Cruz, CA 95064, USA}
\email[]{}

\author[0000-0001-8170-7072]{Daniella Bardalez Gagliuffi}
\affiliation{Amherst College, Department of Physics \& Astronomy, 25 East Drive, Amherst, MA 01002, USA}
\email{ dbardalezgagliuffi@amherst.edu}

\author[0000-0002-7352-7941]{Kevin B. Stevenson}
\affiliation{Johns Hopkins APL, 11100 Johns Hopkins Rd, Laurel, MD 20723, USA}
\email{Kevin.Stevenson@jhuapl.edu }

\author[0000-0001-5365-4815]{Aarynn L. Carter}
\affiliation{Space Telescope Science Institute, 3700 San Martin Drive, Baltimore, MD 21218, USA}
\email{aacarter@stsci.edu}

\author[0000-0001-6251-0573]{Jacqueline K. Faherty}
\affiliation{Department of Astrophysics, American Museum of Natural History, 79th street and CPW, New York, 10023, NY, USA}
\email{jfaherty@amnh.org}

\author[0000-0002-9573-3199]{Massimo Robberto}
\affiliation{Space Telescope Science Institute, 3700 San Martin Drive, Baltimore, MD 21218, USA}
\email{}

\author[0000-0002-0140-4475]{Fred C. Adams}
\affiliation{Department of Physics, University of Michigan, Ann Arbor, MI 48109, USA}
\affiliation{Department of Astronomy, University of Michigan, Ann Arbor, MI 48109, USA}
\email{fca@umich.edu}

\author[0000-0002-1699-2222]{Cian O'Toole}
\affiliation{School of Physics, Trinity College Dublin, The University of Dublin, Dublin 2, Ireland}
\email{}

\author[0009-0008-9086-8095]{Merle A. Schrader}
\affiliation{School of Physics, Trinity College Dublin, The University of Dublin, Dublin 2, Ireland}
\email{schradem@tcd.ie}

\author[0000-0002-1652-420X]{Giovanni M. Strampelli}
\altaffiliation{Newton International Fellow}
\affiliation{Institute for Astronomy, University of Edinburgh, Royal Observatory, Blackford Hill, Edinburgh, EH9 3HJ, UK}
\email{}

\begin{abstract}
We present the first population-scale JWST/NIRCam time-domain survey of young substellar worlds in the Orion Nebula Cluster (ONC): 36 hr of 1.6 and 2.5~$\mu$m monitoring of several hundred sources spanning planetary-mass objects, brown dwarfs, and low-mass stars, with typical point-to-point precisions of $\sim$0.5\% per minute and sensitivity to variability at the parts-per-thousand level. Nearly forty of the sources have masses below $13\,M_{\rm Jup}$, more than doubling the published census of planetary-mass light curves. At an age of $\sim$1\,Myr and with masses of 1--100\,M$_{\rm Jup}$, the objects in this survey occupy a regime where atmospheres, disks, magnetic activity, and satellite systems are still being shaped by formation. We describe our observing strategy, light curve extraction, source classification, mass-estimation framework, membership metrics, and provide an overview of the survey results. The light curves reveal widespread variability, including rotational/quasi-periodic modulations, $\sim$25 substellar dippers, and about 10 flaring sources that provide evidence for magnetic activity into the planetary-mass regime. We also identify candidate transit events in a small number of young (sub)stellar and planetary-mass light curves. Among these is STORM~58 (host mass $\sim$8.5\,M$_{\rm Jup}$), a candidate multi-moon system with an architecture surprisingly analogous to the moons and rings of the Solar System giant planets. If the transiting systems are confirmed, they will demonstrate that young star-forming regions may provide a path towards detecting a population of substellar companions, opening an age, host-mass, and companion parameter space inaccessible to prior surveys. Together, the GO~8155 results open a new frontier for planetary-mass time-domain astrophysics.
\end{abstract}


\section{Introduction}

Time-domain observations of stars have revealed brightness variations arising from a diverse range of phenomena, including rotational modulation, magnetic activity, stellar pulsations, and the presence of transiting companions.
Specifically, population-scale monitoring has enabled measurements of stellar rotation periods and the evolution of stellar magnetic activity across a broad range of ages \citep{2003ApJ...586..464B,2009ApJ...695..679M,2014ApJS..211...24M,2016Natur.529..181V,Soares-Furtado2020}. 
Transit surveys such as Kepler/K2 \citep{2010Sci...327..977B,2014PASP..126..398H} and the Transiting Exoplanet Survey Satellite \citep[TESS; ][]{2015JATIS...1a4003R} have discovered thousands of transiting planets, revealing the statistical properties and demographics of planetary systems and their architectures \citep[e.g.,][]{2015ARA&A..53..409W,2017AJ....154..109F,2018AJ....155...48W}. 
These surveys demonstrate that high-precision, population-scale time-domain observations can uncover physical processes and trends that are not possible with studies of individual systems.

Achieving comparable surveys of substellar populations has remained a major observational challenge.
Prior optical time-domain surveys have been optimized for main-sequence stars \citep{2006PASP..118.1407P,2009A&A...506..411A,2010Sci...327..977B,2014PASP..126..398H,2015JATIS...1a4003R}, whereas brown dwarfs and free-floating planetary-mass objects (FFPs) are intrinsically faint at optical wavelengths and emit much more strongly in the near-infrared \citep[NIR; ][]{2019PASP..131k4401T,2021A&A...645A.100S}. 
Extending time-domain surveys into the NIR introduces its own challenges: ground-based observations are limited by the bright and variable infrared (IR) sky \citep{1993PASP..105..940M}, while space missions such as Kepler and TESS operate primarily at visible wavelengths and therefore have limited sensitivity to much cooler substellar objects. 
Consequently, no previous survey has combined the sensitivity, cadence, and sample size needed to study large populations of young substellar objects with the same fidelity as optical stellar surveys.

Substellar atmospheric variability traces physical processes that fundamentally differ from those that dominate in stars. 
Given that brown dwarfs and FFPs cool and fade continuously after formation \citep{2001RvMP...73..719B}, their atmospheric properties evolve throughout their lifetimes. Their light curves encode the effects of patchy clouds, vertical mixing, hot spots, chemical disequilibrium, and evolving substellar atmospheric structure \citep{2013ApJ...768..121A,2017AstRv..13....1B,2025ApJ...981L..22M,2025A&A...702A...1N}. Simultaneous multi-band monitoring provides a powerful probe of these processes as different wavelengths sample different atmospheric pressure levels, producing wavelength-dependent amplitudes and phase offsets \citep{2012ApJ...760L..31B,2026ApJ...997..136O}. 

Observations with the Spitzer Space Telescope \citep{Werner2004}, Hubble Space Telescope \citep[HST;][]{Chaisson1990} and James Webb Space Telescope \citep[JWST;][]{Gardner2006} have demonstrated the power of this approach for individual objects and small samples of substellar worlds \citep[e.g.,][]{2015ApJ...799..154M,2018AJ....155...95B,2022ApJ...924...68V,Radigan2014,Apai2017,Vos2020,2024ApJ...965..182F}, yet how substellar variability depends on mass, age, and environment remains poorly constrained.

Other time-domain phenomena at the lowest masses remain even more poorly explored. While variability surveys have monitored young brown dwarfs \citep{2010ApJS..191..389C,2015ApJ...809L..29S,Moore2019}, these studies have not yet established whether magnetic flaring persists into the planetary-mass regime \citep{2018ApJ...861...76P}. 
Likewise, searches for companions transiting self-luminous substellar objects have thus far been limited to relatively small samples with limited sensitivity to small companions \citep{2017MNRAS.464.2687H,2022AJ....163..253T,2024AJ....168...54L,2025ApJ...992L..16H,2025AJ....170..357W}. 
Large, population-scale IR surveys of young clusters therefore have the potential to address several outstanding questions simultaneously: how atmospheric variability changes across the stellar-to-substellar boundary and into the planetary-mass regime within a coeval population; whether flaring and magnetic activity persist to planetary masses; whether young brown dwarfs host close-in planets; and whether planetary-mass worlds host exomoons.

Current space-based IR monitoring facilities provide the sensitivity, photometric stability, observational cadence, and monitoring baseline continuity required for such studies. 
JWST now enables high-precision light curves for large samples of young substellar worlds, while the Nancy Grace Roman Space Telescope \citep[Roman;][]{Spergel2015} may ultimately extend this capability to much wider fields and longer temporal baselines \citep{2023PASP..135a4401L}. 
Together, these IR space-based observatories have the potential to transform time-domain studies of substellar worlds from detailed investigations of individual objects into systematic, high-precision surveys of entire populations.

In this work, we present the methodology and an overview of the principal findings from JWST program GO~8155, the first population-scale NIRCam time-domain survey of young substellar worlds. 
The program consisted of 36~hr of simultaneous 1.6 and 2.5\,$\mu$m monitoring of approximately 500 sources in the Orion Nebula Cluster (ONC). 
This paper establishes the observational and analysis framework for the accompanying paper series. Herein, we describe the observing strategy, our light curve extraction techniques, photometric measurements of sources, variability morphology classification, host-property estimation framework, and source membership assessment. We also summarize the newly discovered variability phenomena, light curve morphologies, and candidate transit events identified within the survey. 
GO~8155 is the first large-scale JWST light curve monitoring program, providing an opportunity to study, within a single exceptionally young population, how time-domain behavior varies across the stellar and substellar (including into planetary-mass) regimes with uniform, high-precision observations.

\section{Observations}\label{sec:obs}

\subsection{The Orion Nebula Cluster}\label{sec:oncSTuff} 

The ONC is one of the nearest and densest regions of ongoing star formation, making it one of the best-studied laboratories for investigating the earliest stages of stellar and substellar evolution \citep{2010ApJ...722.1092D,2020ApJ...896...79R}. 
Located at a distance of 390\,pc \citep{2018A&A...619A.106G,2025MNRAS.537.3313H}, the ONC contains thousands of members from massive O- and B-type stars to planetary-mass worlds.
GO~8155 targets the central ONC, including the Trapezium region, one of the youngest regions of the complex, with a characteristic age of $\sim$1.0$^{+1.0}_{-0.5}$\,Myr \citep{1998ApJ...492..540H,Jeffries2007,2014ApJ...787..109G,2021ApJ...908...49F}, although some individual systems have estimated ages as young as 0.1\,Myr \citep{2026MNRAS.545f1975C}.
Its combination of proximity, youth, source density, and prior studies has made the ONC a benchmark for studies of the initial mass function, circumstellar disks, accretion, magnetic activity, high-irradiation environment, and early stellar and substellar evolution \citep{1997AJ....113.1733H,1998AJ....116.1816H,2002ApJ...573..366M,2005ApJS..160..401P,2012ApJ...755..154M,2013ApJS..207...10R}.

Prior surveys have established the ONC as one of the best-characterized young stellar and substellar populations. For example, deep HST observations identified hundreds of brown dwarfs and planetary-mass candidates \citep{2020ApJ...896...79R,2020ApJ...896...80G}, while more recent JWST observations have extended the census to still lower masses \citep{2023arXiv231003552M,2024AJ....168..230L,2024ApJ...975..162L,2025MNRAS.542L.126L,2025MNRAS.537.3313H}.

The ONC also has a long history of time-domain monitoring.
Decades of ground-based optical and NIR monitoring have measured stellar rotation,  spot modulation, accretion-driven variability, dippers, flares, and eclipsing systems, with surveys extending from stars into the brown-dwarf regime
\citep{1990PASP..102..726W,1991ApJ...383L..75M,1995AJ....110.1735E,1996AJ....111..283C,1999AJ....117.2941S, 2000AJ....119..261H,2006Natur.440..311S,2007MNRAS.380..541I,2009A&A...502..883R,2015AJ....150..132R}.
More recent wide-field ground-based surveys have further characterized flares, dippers, and rotation throughout the broader Orion complex
\citep{2020MNRAS.497..809J,2023MNRAS.521.1700M,2024A&A...691A.358N}, while space-based observations with Spitzer and Herschel have probed mid- and far-IR variability associated with disks, accretion, and eclipsing systems despite their comparatively modest angular resolution
\citep{2011ApJ...733...50M,2012ApJ...753..149M,
2012ApJ...753L..35B}.
While the ONC has a long history of time-domain monitoring, prior surveys were limited by a combination of sensitivity, angular resolution, wavelength coverage, and sample size. As a result, they primarily characterized stellar populations and only the brightest substellar members, with essentially no population-scale monitoring of planetary-mass worlds.

GO~8155 builds on this foundation by combining JWST's angular resolution, photometric precision, IR sensitivity, and continuous simultaneous dual-band monitoring. The combination of JWST's capabilities and the ONC's properties makes it possible to conduct a survey that was previously infeasible.
Stellar densities in the central cluster reach $\sim10^4$\,stars\,pc$^{-3}$ \citep{1998ApJ...492..540H}, allowing hundreds of young objects to be monitored simultaneously within a single NIRCam field of view (FOV). 
Moreover, the cluster's youth and proximity enable high-precision photometric monitoring of even its faintest (planetary-mass) members that remain self-luminous from formation.
Although the F250M field spans only $128\arcsec \times 128\arcsec$, corresponding to approximately 0.24\,pc at the distance of the ONC, it contains about 500 detected sources (almost all of which are ONC members; see section \ref{members}). 
We construct unsaturated light curves for 252 of these sources, enabling this single JWST pointing to probe a population spanning several orders of magnitude in mass, from stars to brown dwarfs and planetary-mass worlds.
More distant massive star-forming regions may contain larger or still denser young populations \citep{dezeeuw1999,Zeidler2015}, but their substellar members are correspondingly fainter and more difficult to separate from neighboring sources and structured nebular emission. 

The youth of the ONC also makes it an exceptional environment for transit searches around substellar hosts. 
Brown dwarfs and planets have inflated radii at these early evolutionary stages, increasing the geometric probability that close-in planets, satellites, and moons transit their hosts \citep{Limbach2021,2023PASP..135a4401L}.
Combined with the precision and stability of JWST, GO~8155 provides the first opportunity to search for transiting companions across a large population of young substellar objects.

\subsection{JWST Observational Setup}\label{sec:setup} 
\begin{figure*}[]
\centering
\includegraphics[width=0.75\textwidth]{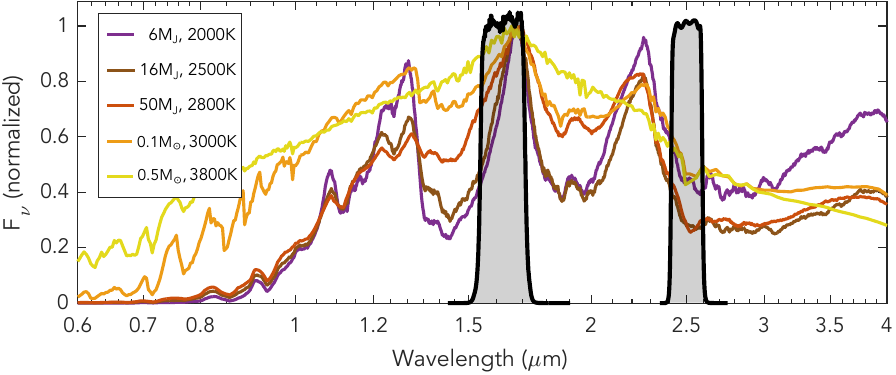}
\caption{The two NIRCam filters (F162M and F250M; shaded regions) are overlaid on normalized, theoretical SEDs \citep{2012RSPTA.370.2765A,2013A&A...553A...6H} of planetary-mass, substellar, and stellar objects to illustrate the bandpass coverage of these observations. Legend labels give the model effective temperature and the approximate mass corresponding to that temperature at an age of 1\,Myr, using the Sonora/Bobcat or BHAC15 evolutionary grids \citep{marley2018,2021ApJ...920...85M,Baraffe2015}. Each spectrum is normalized independently in $F_\nu$. The spectra are included only to illustrate representative SEDs and filter placement and are not used for fitting individual ONC sources or as inputs to the retrieval analysis described in Section~\ref{sec:host_properties}.}
\label{filtersSEDs}
\end{figure*}

The GO~8155 \citep{2025jwst.prop.8155L} program obtained two JWST/NIRCam full-field time-series observations of the ONC from 2025 September 24--28. 
The observations consisted of two continuous $\sim$18\,hr monitoring blocks separated by a $\sim$29.5\,hr gap, for a total of 36\,hr of monitoring. This gap was implemented because the JWST Astronomer's Proposal Tool (APT) indicated that the data-volume limit was reached after $\sim$18\,hr for full-field, dual-band NIRCam time-series observations. Subsequent discussions with the JWST Help Desk clarified that longer uninterrupted observations are possible. 
Future programs may therefore obtain uninterrupted full-field, dual-band NIRCam time series spanning substantially longer ($\sim$100 hr) baselines. 

\begin{figure*}[]
\centering
\includegraphics[width=0.96\textwidth]{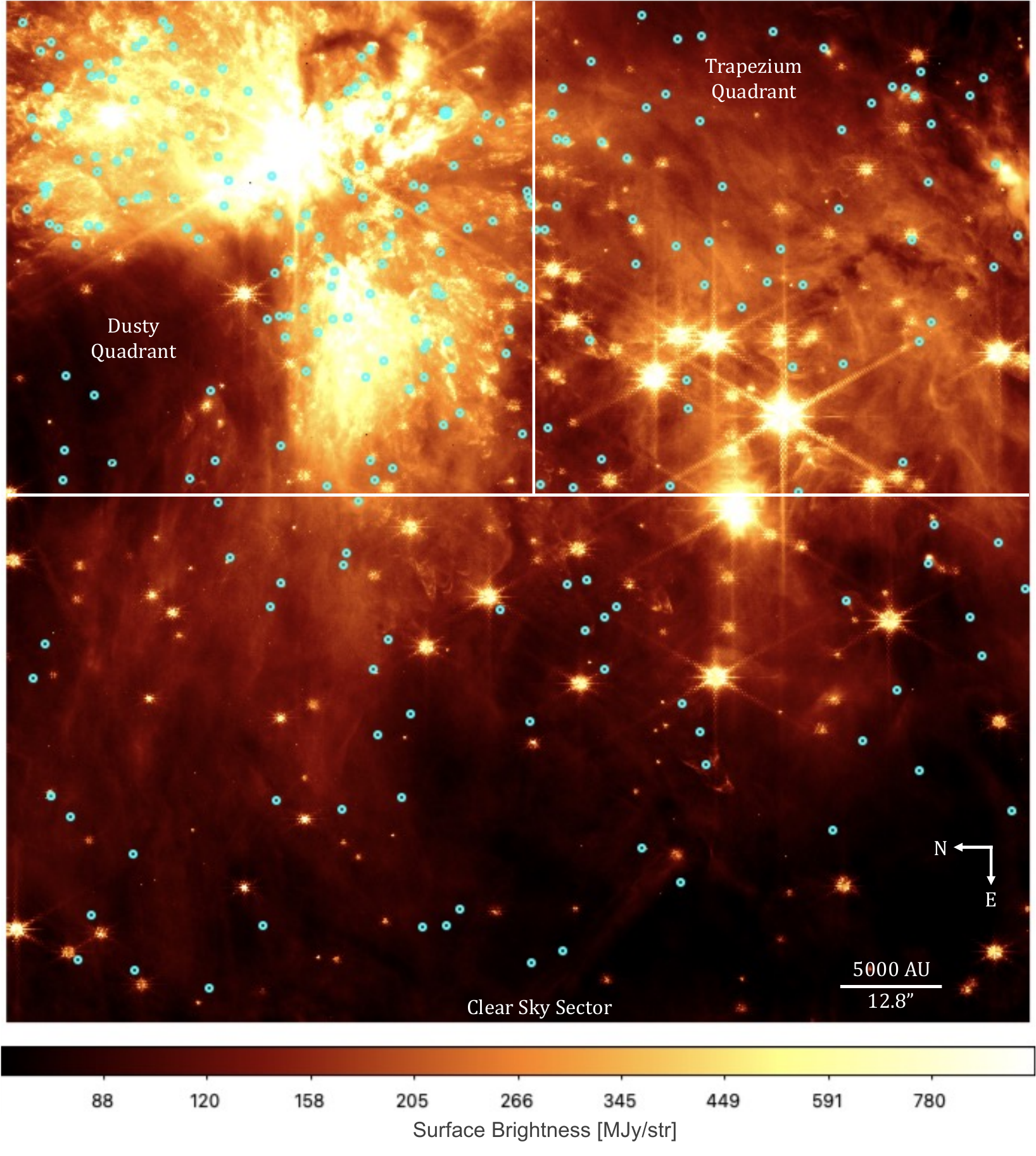}
\caption{A single-frame image of NIRCam/F250M data obtained as part of this survey. We used the \texttt{FULLP} time-series subarray, which provides a field of view of $128'' \times 128''$ in the long-wavelength (F250M) channel and $64'' \times 64''$ in the short-wavelength (F162M) channel (only the Trapezium quadrant was imaged in F162M in this dataset). Regions of the image are labeled for ease of reference. Unsaturated F250M sources for which we constructed light curves are marked with cyan circles (252 sources). The field contains a comparable number of saturated sources, for a total source count of $\sim$500. At 390\,pc, the full F250M field of view spans just $0.24\,\mathrm{pc}$ across, yet contains $\sim$500 sources. Assuming a comparable line-of-sight depth, this corresponds to a stellar number density a few $\times 10^{5}$ times that of the solar neighborhood. \texttt{NaN} values have been replaced via simple interpolation for visualization purposes only in this figure.}
\label{Footprint}
\end{figure*}

We used the \texttt{FULLP} time-series subarray with  the \texttt{RAPID} readout pattern and 5 groups per integration, corresponding to a 54\,s integration time. 
The \texttt{FULLP} subarray provides a $64''\times64''$ short-wavelength field of view and a $128''\times128''$ long-wavelength fields of view. Simultaneous imaging was obtained in the F162M ($\lambda_{\rm c}=1.627\,\mu$m; 1.542--1.713\,$\mu$m) and F250M ($\lambda_{\rm c}=2.503\,\mu$m; 2.412--2.595\,$\mu$m) filters.
F162M samples a narrower wavelength range within the H-band, while F250M lies redward of the standard K-band.
Because of the NIRCam optical layout, F162M covers only one quadrant of the larger F250M field. 

The observations were executed as a blind pointing, without target acquisition. Possibly as a result of this, the nominal GO~8155 pointing is offset from the true astrometric solution by $\sim$1$''$, although the correct coordinates are used in JWST/NIRCam ONC imaging in GTO~1256. This does not affect our relative results, but users working directly with the images should account for this offset.

The program was designed primarily to study substellar variability, although several additional time-domain science cases motivated the observing strategy.
The F162M and F250M filters were chosen to provide optimal sensitivity to the lowest-mass sources, avoid saturation from the bright background nebulosity, and cover wavelengths where these low-mass sources are relatively bright.
The two filters are overlaid on representative theoretical substellar spectra in Figure~\ref{filtersSEDs}. 
Observations at substantially longer wavelengths would be challenging in this field (F250M is the shortest wavelength filter in the NIRCam longwave channel).
Although cooler and more highly extincted sources are brighter at longer wavelengths, nebular emission from gas and dust also rises rapidly, eventually dominating over faint sources and driving detector saturation. F250M is thus a practical compromise between maximizing our sensitivity to the lowest-mass, most highly reddened objects and maintaining manageable background levels (due to the nebulosity in the Trapezium region).

Figure~\ref{Footprint} shows the NIRCam F250M footprint in the ONC for this observation. This location in the ONC was chosen as it maximizes the number of substellar worlds we can observe with this program. To maximize the number of substellar sources captured in our footprint, we leveraged the catalog from \cite{2020ApJ...896...80G}, which provided the magnitude, extinction, and mass estimates for sources in the ONC. 

The expected photometric performance is sufficient to detect low-amplitude variability across the planetary-mass regime. 
For an 18\,mag source, corresponding approximately to a 5--12\,M$_{\rm Jup}$ object depending on extinction, the JWST ETC predicted 1\,hr photometric precision slightly better than 0.1\% in F162M and slightly worse than 0.1\% in F250M.  
F162M generally provides the highest precision, although F250M becomes more sensitive for the most highly extincted objects.

For unextincted objects, the unsaturated mass range extends from $\sim$0.5--30\,M$_{\rm Jup}$.
Given that extinction varies strongly across the field, many higher-mass brown dwarfs also remain unsaturated. 
We construct light curves for 252 unsaturated sources. Of these, about 100 light curves are a mix of real, variable sources that are extended (not clean point sources) or dust clumps that are not real sources. Almost all ($\gtrsim95-99\%$) of our sources are ONC members (see section \ref{members}). Thirty-six of the 252 unsaturated sources were observed in both NIRCam bands. The unsaturated, dual-band sample is the best characterized in this study: we have reported masses for 30 of the 36, of which 11 are planetary mass, 17 are brown dwarfs and 2 are low-mass stars.
We construct light curves for an additional 231 saturated sources, including mid- and high-mass brown dwarfs and stars, that are also present in the field. However, there are some additional extremely bright sources (beyond the 252 unsaturated and 231 saturated light curves) that were too saturated for our current light curve building methods. 
In this study, we focus on the primary sample of unsaturated sources and highlight the survey's initial discoveries; subsequent papers in the series will present additional analyses of the broader population. The GO~8155 observations are publicly available through MAST \citep{MAST}.


\section{Data Reduction}\label{sec:Reduction}

\subsection{Identification of sources}\label{sourceID}

We first attempted an automated source search across the FOV, but found that this approach missed many faint or saturated sources and frequently misidentified structure in the diffraction spikes of the brightest stars or in the nebulosity as real sources. We therefore identified sources manually using \texttt{SAOImageDS9} \citep{ds9}. In each band, we marked all visually plausible sources with region files. When the identification was ambiguous, for example when a source-like peak could instead be a compact clump of dust or nebulosity, we retained the candidate. This conservative approach was appropriate because the cost of extracting an additional light curve is small, and the light curve behavior itself often helps distinguish genuine variable sources from background nebulosity or unidentified structure. Specifically, around 100 of our identified sources exhibited some degree of extended, non-point-source-like structure. Although many of these did not show detectable variability, a substantial subset did, and there was no way to determine a priori which candidates were genuine sources rather than compact clumps of nebulosity. In these cases, the presence of variability itself provided evidence that the candidate was associated with a genuine source.

Sources were flagged independently in F162M and F250M and assigned STORM identifiers, which serve as catalog designations for sources identified in our survey and do not imply confirmed ONC membership (although almost all sources are members; see section \ref{members}). STORM is the survey/catalog name and is not an acronym. We initially assigned separate STORM numbers to objects detected in the two bands, although throughout this paper series we generally use the F250M-based identifier because nearly all sources are detected in F250M, whereas F162M covers only one quarter of the NIRCam long-wavelength FOV. In total, we initially flagged 53 unsaturated F162M sources (STORMs 001--053), 252 unsaturated F250M sources (STORMs 054--305), 66 saturated F162M sources (STORMs 306--372), and 231 saturated F250M sources (STORMs 373--603).  Given the size of the dataset, this paper series focuses primarily on the unsaturated sources. Most unsaturated sources have estimated masses of $\sim$1--50\,M$_{\rm Jup}$, although some higher-mass sources remain unsaturated in regions of high extinction. The saturated sample spans mid-mass brown dwarfs through massive stars.

The detector coordinates and sky positions of all flagged sources were saved as region files and converted into the source catalog used for subsequent analysis. The unsaturated F250M sources are circled in Figure~\ref{Footprint}.

\subsection{Light curve production}\label{LCs}

We produced light curves using a pipeline that was originally developed for and tested on data from the Kepler \citep{Borucki2010} and TESS \citep{Ricker2015} missions, but adds new optimizations and complexity to handle the peculiarities of JWST data. We refer to it as the Orion MoonGazer (OMG) pipeline. 

\subsubsection{Generation of postage stamps}
Our light curve reduction pipeline builds on heritage from the Kepler and TESS missions, which both optimize their downlink efficiency by saving and downloading to Earth only small regions of images surrounding targets of interest. These small imagettes, colloquially known as ``postage stamps,'' can then be analyzed on the ground on a target-by-target basis to extract light curves and perform diagnostic tests. Even though we downloaded the full NIRCam FOV at the highest cadence for our GO~8155 observations, we replicate the ``postage stamp'' strategy on the ground in order to facilitate use of the tried-and-true methods developed for these earlier missions. 

We started by downloading the \texttt{*rateints.fits} files from the MAST archive for the full GO~8155 time-series observations. These products were generated with version 1.20.2 of the JWST Calibration Pipeline using CRDS context \texttt{jwst\_1464.pmap}. We note that we compared light curves extracted from the \texttt{*rateints.fits} and \texttt{*calints.fits} products for one representative source. The resulting photometric precision was comparable, with differences of only a few percent and no clear preference for either data product. { One of the main differences between the products is flat fielding, however, because the nebulosity is so high in this region, we suspect the flat fielding is less important for our relative photometric precision than it may be in regions where the background emission is low. Although we suspect that a source-by-source comparison of light curves constructed with both products could result in a marginal increase in precision, we suspect this difference will be small in this ONC region (with $\sim$1000$\times$ higher background emission than a random pointing.} For each source, we constructed an $80 \times 80$ pixel datacube cutout in each filter and visit, centered on the detector positions identified by visual inspection in \texttt{DS9}. These initial source positions were determined by manually flagging the target locations in the detector images.

Because we manually identified positions, they were generally only accurate to within a few pixels and not always perfectly centered. We allowed a small recentering step when constructing the cutouts. Specifically, starting from the by-eye detector position, we estimated the local source centroid within a 3-pixel radius and then rounded this position to the nearest detector pixel when defining the cutout. No shifting, resampling, or interpolation of the detector images was performed. The recentering was performed on a small image stamp constructed from the time-series data, using an estimate of the local source position while ignoring non-finite pixels. We used this small search radius because the fields are crowded and, in some cases, nearby sources, diffraction structure, saturation, or bad pixels can cause an automated centroiding algorithm to lock onto the wrong features. For sources where the recentering was unreliable or where the source core was saturated or affected by bad pixels, the original hand-identified position was retained.

This procedure was not intended to produce sub-pixel-perfect centering for every source. The initial manually identified positions were already accurate to within a few pixels, and the subsequent light curve extraction procedure was designed to allow small shifts in the source's position. For each source, filter, and visit, we saved the resulting time-series image cutout as a FITS datacube. We also stored the corresponding integration timestamps and uncertainty arrays as additional FITS extensions. These cutout cubes formed the basis for the light curve extraction and analysis described below.

\subsubsection{Telegraphic pixel identification}

The NIRCam detectors, especially the longwave detector observing at F250M, have a substantial number of ``telegraphic'' pixels, whose sensitivity flickers intermittently between high and low states (producing light curves that look like a telegraph voltage trace, hence the name). This phenomenon exists in optical detectors, but was rare enough in the Kepler and TESS detectors that no specialized processing was needed to produce high-quality light curves. However, the NIRCam HgCdTe H2RG detectors have many more telegraphic pixels that contaminate light curves and introduce non-astrophysical signals.

We therefore designed an algorithm to identify and flag telegraphic pixels in the NIRCam images. The characteristic signature of telegraphic pixels is a repeated high signal-to-noise ratio jump in the pixel flux values that takes place on the timescale of a single exposure. The changes effectively look like step functions in the pixel flux values. To identify these events, we calculated two metrics for each pixel. First, we calculated a point-to-point deviation metric for each pixel at each time $t_i$, $\mathcal{M}_{p2p}$ normalized to the scatter in the pixel flux values: 

\begin{equation}
    \mathcal{M}_{p2p} = \frac{|f_{i+1} - f_i|}{\sigma_{p2p}}
\end{equation}
\noindent where $f_i$ is the flux value at time $t_i$, $f_{i+1}$ is the flux value at the time of the next exposure $t_{i+1}$, and $\sigma_{p2p}$ is a robust estimator of the scatter in the light curve defined by: 
\begin{equation} \label{p2pscatter}
    \sigma_{p2p} = \frac{1.48}{\sqrt{2}}\rm{median}(|f_{i+1} - f_i|) 
\end{equation}
\noindent Here, the factor of 1.48 is roughly the ratio of the standard deviation of a Gaussian distribution to its median absolute deviation, while $\sqrt{2}$ accounts for differencing between two independent samples. 

The second metric we calculated was $\Delta \chi^2_{red}$, the improvement in the reduced $\chi^2$ (that is, $\chi^2$ per degree of freedom in the fit) between two separate least-squares fits to small chunks (20 exposures) of the pixel light curve: one fit describing the short light curve segment with a linear trend plus a constant offset, and one describing the short light curve segment with a linear trend, a constant offset, and a step function. For every pixel, we looped through each time stamp in the light curve (centering the window of 20 exposures and the step function around each individual time stamp), and performed each fit via matrix inversion (iteratively excluding 3$\sigma$ outliers) and measured the improvement in reduced $\chi^2$. 

For most objects in our sample (including the transiting exomoon candidate host STORM 58, discussed in Section \ref{sec:storm58}), we identified telegraphic pixels based only on $\mathcal{M}_{p2p}$. For these objects, we considered a pixel to be telegraphic if its time series had at least two jumps where $\mathcal{M}_{p2p}$ was greater than 15, or if it had at least four jumps where $\mathcal{M}_{p2p}$ was greater than 10. The result of this was that strongly telegraphic pixels were identified and no pixels were incorrectly flagged as telegraphic, but some pixels with lower amplitude telegraphic behavior remained. 

We therefore developed another, more sensitive search for telegraphic pixels for a subset of the objects in our sample. By eye, we inspected light curves generated without a telegraphic pixel correction and looked for evidence in the summed light curves of contamination from these systematics. We identified a list of 24 such objects. For these objects in particular, we defined a new metric, $\mathcal{M}_{comb} = \Delta \chi^2_{red} \times \mathcal{M}_{p2p}$. We considered any pixel with at least one value of $\mathcal{M}_{comb} > 10$ to be telegraphic. By requiring both a large single-point deviation and a significant improvement in the quality of the fit by adding a step function, we increase the test's sensitivity to telegraphic behavior without incorrectly flagging any (at least in our spot checks) good pixels as telegraphic. 

Telegraphic pixels were sparse overall, but because they tend to cluster spatially, some cutouts contained 3-5 affected pixels near a source. Once we identified the telegraphic pixels, we effectively excluded them from aperture photometry by setting their values equal at all times to the value of the flux from the background annulus (described in Section \ref{photometricextraction}), which after subtracting the background flux sets the contribution of the pixel to zero. JWST's exquisitely stable pointing and thermal state make it possible to exclude pixels (even those within the core of an object's point spread function) without introducing pointing-related systematic errors. Therefore, this was a simple and effective way to eliminate the impact of telegraphic pixels from our light curves. 

Although the fits we performed measuring the best-fit step functions raise the possibility that we could correct for the telegraphic behavior by dividing the step model at points where $\mathcal{M}_{comb}$ indicates a telegraphic jump, we opted, for simplicity and to reduce the risk of introducing false signals into the final light curve, to exclude the affected pixels at the expense of some additional photon noise.

\subsubsection{Imputing pixels with intermittently null values}

The JWST \texttt{rateints} images contain pixels with null (\texttt{NaN}) values. Some of the pixels with null values are consistently null over the entire 36 hours of observations (often because the pixels are saturated by bright sources). In these cases, we excluded these pixels from aperture photometry using the same strategy as we did for the telegraphic pixels: setting the pixel values at all times equal to the flux from the background annulus, effectively zeroing-out their contribution to the light curve. However, a large number of pixels showed null values only intermittently. Instead of excluding all of the pixels with any intermittent null values, we chose to impute those null values and recover usable aperture photometry from those points. 

We performed the imputation by scaling the values of surrounding pixels based on an empirical model of the JWST Pixel Response Function (PRF). The PRF is the pattern that a point source makes on the detector; it is effectively the point spread function of the telescope convolved with the pixel scale of the detector and sampled at the locations of the detector pixels. We calculated the empirical PRF by identifying all of the individual JWST images with no null pixel values within the photometric aperture and median-combining those images. Then, for each image containing a pixel with an intermittent null value, we measured the average ratio between the empirical PRF and the image for all of the non-null pixels, and set the value of the null pixel equal to the product of the empirical PRF and that ratio. We found that this strategy produced light curve points that were slightly noisier than points without imputed pixel values (as expected due to the increased photon noise), but otherwise nearly identical in their behavior (again, thanks to JWST's exquisite stability). 

\subsubsection{Light curve production} \label{photometricextraction}

After applying corrections for JWST-specific data quirks like telegraphic pixels and intermittent null values and after creating the Kepler-like ``postage stamps'', we extracted light curves using a modified version of the light curve extraction pipeline described by \citet{Vanderburg2014PASP} and \citet{Vanderburg2016ApJS}. The steps undertaken to extract light curves include: 

\begin{enumerate}
    \item \textit{Defining photometric apertures}: The pipeline defines 20 different stationary (also called ``simple'') photometric apertures: 10 nearly circular apertures that include all pixels within some distance (logarithmically spaced values between 0.75 and 13 pixels) of the target star, and 10 irregularly shaped apertures. During the Kepler and TESS missions, the irregularly shaped apertures were matched to the shape of the Kepler or TESS PRF at that location on the focal plane -- due to the wide fields for these telescopes, the shape of the PRF changed considerably over the field of view and was in some places highly asymmetric. Because the JWST PRF is very consistent over the NIRCam field of view and is very symmetric, using this same strategy would produce apertures very similar to the circular apertures. We therefore used a different strategy to define the irregularly shaped apertures. We median-combined the images of the source, and starting from the brightest pixel at the location of the object, we identified all contiguous pixels with flux values greater than a series of 10 thresholds (logarithmically spaced between 0.05$\times$ and 0.5$\times$ the value of the brightest pixel). In order to prevent the apertures from going too large, we removed any pixels from the contiguous region separated by more than 3.66 pixels from the brightest pixel in the center of the PSF. 
    \item \textit{Background measurement}: For each image, we measured the median flux value recorded by pixels within a background annulus surrounding the target object. We defined the background annulus to include all pixels located at distances between 3.66 and 13 pixels from the star. On average, each pixel in our background aperture contains a small amount (about 0.0002) of the total flux from the source, which is negligible compared to the background flux and the light curve uncertainties.  (Note: while we did extract light curves from apertures that include flux used to measure the background, we forced our aperture selection process to always reject any apertures overlapping the background annulus.) We also fitted the time series of background fluxes with a basis spline (with iterative outlier exclusion, see Figure 3 of \citealt{Vanderburg2014PASP}) to effectively high-pass-filter the estimate of background flux. We spaced spline break points every 0.3 days for most objects. For a small number (5) of objects, we observed that the spline overfit the background time series; we identified these objects by hand and used a spline with break points spaced 1.0 days apart. We found that using the high-pass-filtered background flux improved the photometric precision of our light curves by reducing the shot noise from background estimation. 
    \item \textit{Aperture photometry}: We produced raw light curves by summing the flux in the pixels contained within each of the 20 apertures (after subtracting the high-pass-filtered background flux value from each pixel) for each image. 
    \item \textit{Gaussian PSF fitting}: After extracting photometry from each aperture, we made several diagnostic measurements by fitting a simple PSF model (a 2 dimensional Gaussian function) to the target object. We selected the region of the image within 4 pixels of the target (excluding telegraphic pixels or pixels that always had null values) and fitted the following model: 
    
    \begin{equation}
        G(x,y) = C + Ae^{\left [-\frac{(x-x_c)^2}{\sigma_x^2}-\frac{(y-y_c)^2}{\sigma_y^2} - r(x-x_c)(y-y_c) \right]}
    \end{equation}  
    \noindent where $C$ is a constant term representing the background level, $x$ and $y$ are the detector coordinates of each pixel, $x_c$ and $y_c$ are the position of the PSF centroid, $\sigma_x$ and $\sigma_y$ are the width of the Gaussian in two dimensions, and $r$ is a cross term that rotates the long axis of the PSF. The main purpose of this step is to precisely measure the position of the target on the detector and to detect changes to the shape of JWST's PSF, but it also naturally resulted in a (relatively crude) PSF-fitted light curve for each object. We calculated $f_{psf}$, the PSF-fit flux at each point by integrating the Gaussian over all space:

    \begin{equation}
        f_{psf} = \frac{2\pi A\sigma_x\sigma_y}{\sqrt{4-\sigma_x^2\sigma_y^2r^2}}
    \end{equation}
    
    Later on in the process, we use the light curve resulting from these PSF fits to calibrate the offset in the photometry between the two JWST visits to the field since a PSF fit should be less sensitive to slight changes in pointing between the visits than aperture photometry. 
    \item \textit{Systematics correction:} The raw photometry from the GO~8155 JWST observations is remarkably well-behaved, but we were still able to improve the quality of the light curves by performing a systematics correction. Given the relatively small number of targets in our sample (252 unsaturated light curves), the overall philosophy of our systematics correction is to de-correlate the photometric observations with measurements of additional diagnostic parameters \citep[e.g.][]{Bakos2007ApJ}, rather than identifying and removing common-mode trends in observations of many objects \citep[e.g.][]{Stumpe2012PASP}. Following \citet{Vanderburg2019ApJL}, we performed the systematics correction by fitting each light curve with a linear combination of time series vectors of diagnostic parameters from our Gaussian PSF fits (specifically the image centroid position measurements, $x_c$ and $y_c$, the PSF width parameters $\sigma_x$ and $\sigma_y$, and the PSF rotation $r$) and a basis spline (with knots spaced every 0.3 days) to model any real astrophysical variability from the target. We performed the least-squares fits via matrix inversion, iteratively excluding 3$\sigma$ outliers from the fitting process, but retaining them within the light curve itself. 

    \item \textit{Aperture Selection:} We measured the point-to-point scatter ($\sigma_{p2p}$, see Equation \ref{p2pscatter} for the systematics-corrected light curve for each aperture). We rejected all apertures where the photometric extraction region overlaps with the background annulus (namely, the four largest circular apertures), and then from the remaining 16 apertures identified the one that yielded the lowest $\sigma_{p2p}$.

    \item \textit{Calibrating offsets between Visit 1 and Visit 2}: Up until this point, we performed all steps in the light curve generation process for each 18-hour visit independently -- slight changes in the pointing between the two visits mean that some of the optimal apertures usually changed between visits. However, many of our science cases benefit from knowing the relative flux between the visits. The absolute flux level is hard to calibrate for simple aperture photometry, so we use the Gaussian PSF fit light curves to measure the flux offset between the two light curve segments. We take the ratio of the median PSF fit flux between visit 1 and visit 2, and scale the flux of the aperture photometry light curves to have that same ratio. 
\end{enumerate}


\subsubsection{Light curve precision}
\label{sec:lc_precision}

We characterize the empirical precision of the final normalized light curves using the robust point-to-point scatter, $\sigma_{\rm p2p}$, defined in Equation~\ref{p2pscatter}. Across the full sample, the median point-to-point scatter at the native 54~s exposure time/64~s cadence is $\sim$4.5~ppt, with the middle 50\% of light curves spanning 3--8~ppt. After median-binning to one-hour cadence, the median scatter decreases to 1.3~ppt. Thus, the GO~8155 light curves typically achieve sub-percent precision per minute and sensitivity to variability at the parts-per-thousand level.

\subsection{Photometry}

\subsubsection{Photometry on GO~8155}\label{Phot8155}

To obtain absolute calibrated F162M and F250M photometry, we performed a separate aperture-photometry extraction from the Stage~2 NIRCam \texttt{*calints.fits} products. We performed photometry in the native detector frame on every integration in every time-series segment, rather than first combining the data into a single image. This preserved the distribution of measured fluxes within each visit and allowed integrations affected by bad pixels or background contamination to be identified.

We began from the detector positions identified manually in Section~\ref{sourceID} and refined the positions using a median reference image constructed separately for each filter from integrations spanning both visits. For each source, we fitted a two-dimensional Gaussian centroid within a $7\times7$ pixel region. We required at least 60\% of the cutout pixels to be finite and capped unusually bright pixels at the 95th percentile after subtracting the local median, reducing the tendency of the fit to move toward a neighboring source or compact nebulosity. Refined positions were accepted only when the fitted centroid was finite and displaced by no more than 4 pixels from the input position; otherwise, the original position was retained. The same accepted position was used for both visits. We visually inspected diagnostic images showing the input and refined positions, photometric apertures, background annuli, and rejected background pixels.

For each filter, we adopted the 70\% enclosed-energy aperture radius, background annulus, and aperture correction tabulated in the CRDS reference file \texttt{jwst\_nircam\_apcorr\_0005.fits}. The resulting aperture radii were 2.85 pixels for F162M and 2.03 pixels for F250M. 
We measured the source signal using exact fractional-pixel aperture weights. Pixels with data-quality flags or non-finite values were excluded. Because the ONC contains strongly structured nebulosity and a high density of neighboring sources, we conducted sigma-clipping of the valid pixels in each background annulus before calculating the local background. We used sigma-clipping thresholds of $3\sigma$ for F162M and $5\sigma$ for F250M, and we allowed a maximum of 5 iterations. The background was taken as the utilized fractional-area weighted mean of the retained pixels within the annulus.

We separated the data into the two observing visits. For each source, filter, and visit, we combined all valid integration-level measurements from the associated segment files and recorded the mean flux density, median flux density, standard deviation, and number of valid integrations. The standard deviation represents the total within-visit scatter, and includes the measurement noise, residual detector/background systematics, and intrinsic variability.

\subsubsection{Photometry on GTO~1256}\label{Phot1256}

\begin{figure}[]
\centering
\includegraphics[width=0.49\textwidth]{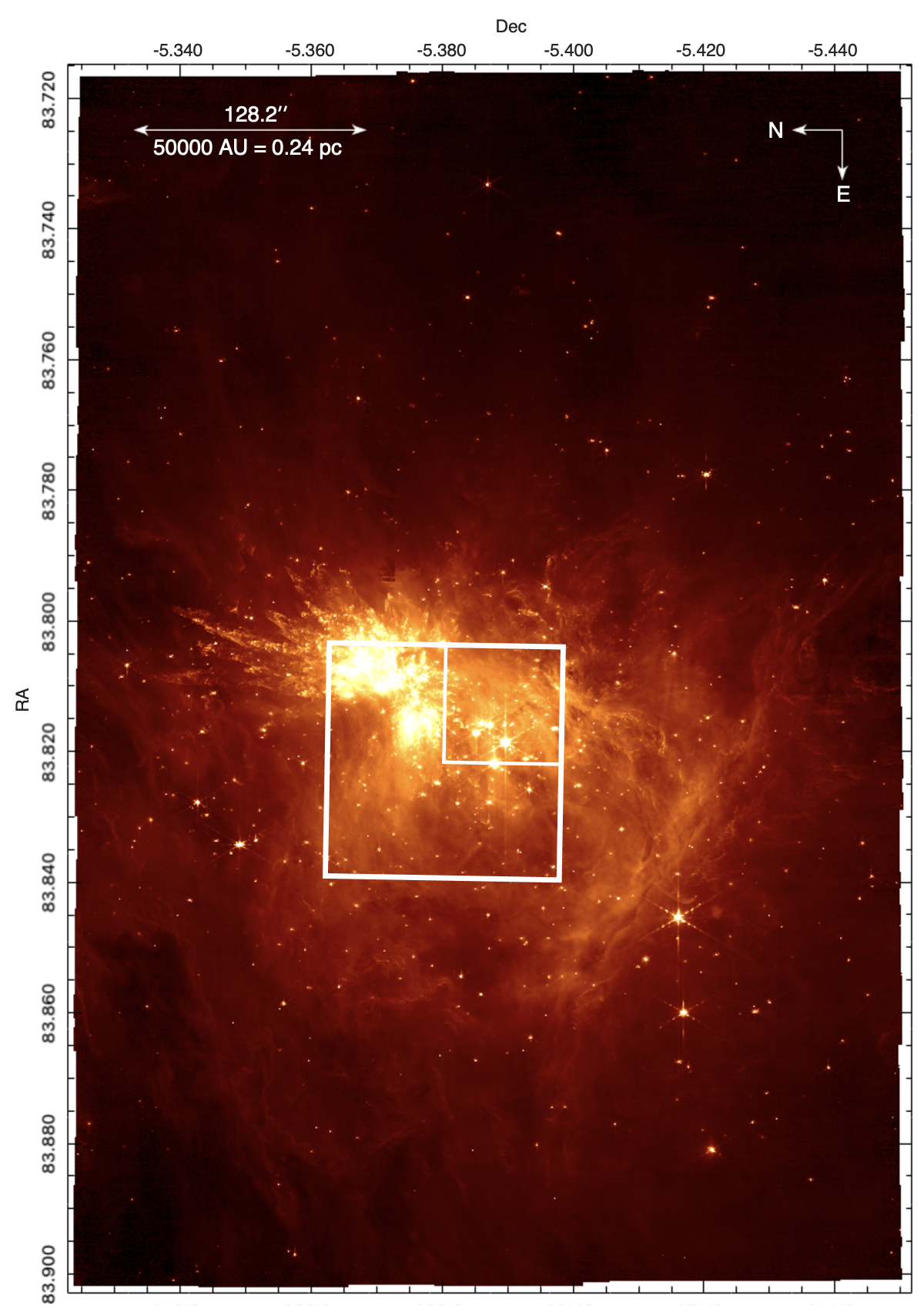}
\caption{The FOV of GTO~1256 with the GO~8155 FOV overlaid. The F162M field is the smaller square whereas the F250M field is the larger.}
\label{GTO1256}
\end{figure}

GTO~1256 was a Cycle~1 JWST/NIRCam imaging survey of the inner Orion Nebula Cluster \citep{2023arXiv231003552M}, covering a $\sim$11$\times$7.5\,arcmin region that is much larger than, but includes, the GO~8155 field (Figure \ref{GTO1256} shows the GTO~1256 FOV with the GO~8155 FOV overlaid). The GTO~1256 survey obtained imaging in 12 filters (F115W, F140M, F162M, F182M, F187N, F212N, F277W, F300M, F335M, F360M, F444W, and F470N) spanning the full NIRCam wavelength range, optimized to identify cool objects and distinguish young ONC members from field-star contaminants using age-, surface-gravity-, extinction-, and disk-sensitive diagnostics. We use these archival data to extract multi-band photometry for the sources analyzed in this paper series wherever the sources are detected and unsaturated. We used the stage 2 data products downloaded from the MAST archive (\texttt{*cal.fits}) that were created using data processing software version 2025$\_$4a and calibration software version 1.20.2. 

These data contain very bright stars with point spread function (PSF) wings extending far across the detectors as well as structured, variable nebulosity. We utilize an empirical PSF-fitting technique to optimally extract photometry and avoid contamination from diffraction spikes and nebulosity. With this technique, we also mask saturated pixels and fit to the rest of the PSF to obtain accurate photometry for bright sources. This same technique has been validated on HST and recently validated and applied to NIRCam, NIRISS, and MIRI data on JWST \citep{DeFurio2019ApJ...886...95D, DeFurio2022ApJ...925..112D, DeFurio2022ApJ...941..161D, DeFurio2025ApJ...990L..63D, Mehta2026AJ....171...56M}.

We used PSF model libraries that each contain twenty-five PSF models for each NIRCam detector and several filters and are derived from observed NIRCam data \citep{Libralato2023ApJ...950..101L}. Each set of twenty-five PSF models is representative of PSFs equally spaced by 512 pixels across a detector for the filter in question. Each PSF is four times oversampled, providing information at every quarter of a pixel. To construct a single PSF model for any position on the detector, we perform the same calculations for each pixel. First, we take the four closest PSF models to the position in question, perform a bicubic interpolation of each of the supersampled PSFs at the location of the PSF corresponding to the appropriate pixel, and then perform a linear interpolation of those values based on the PSF models' proximity to the position in question. This generates a unique PSF for every input centroid, see \citet{Anderson2000, Anderson2016} for more details on the PSF construction. For data where PSF model libraries are not available, we use the nearest, most similar filter to obtain photometry, e.g. we used the F182M library for the F187N data.

As described in \citet{DeFurio2023ApJ...948...92D}, we used the nested sampling routine PyMultinest \citep{Feroz2009, Buchner2014A&A...564A.125B}  to adequately sample the full parameter space to identify the best-fit single PSF solution. Our PSF model includes four parameters: x and y centroid, source flux, and background flux per pixel (a constant across the cutout). Our starting position was defined as the center of the brightest pixel for the source in question, and we set our priors as -2 pixels $\leq$ x-centroid $\leq$ 2 pixels,  -2 pixels $\leq$ y-centroid $\leq$ 2 pixels, -2 $\leq$ log(flux [uJy]) $\leq$ 4, and  -2 $\leq$ log(background flux per pixel [uJy]) $\leq$ 2 where the x/y centroids are offsets relative to the starting position. We used the NIRCam aperture corrections downloaded from the CRDS database \footnote{https://jwst-crds.stsci.edu/} to correct for the flux not included in our PSF model, i.e. beyond 12 pixels in radius. We fit each dither position independently, and then averaged the best-fit across each dither to obtain the photometry measurement for the source in question.

\section{Classifying Light Curve Morphologies}\label{sec:Morphologies}

\begin{figure*}[]
\centering
\includegraphics[width=0.96\textwidth]{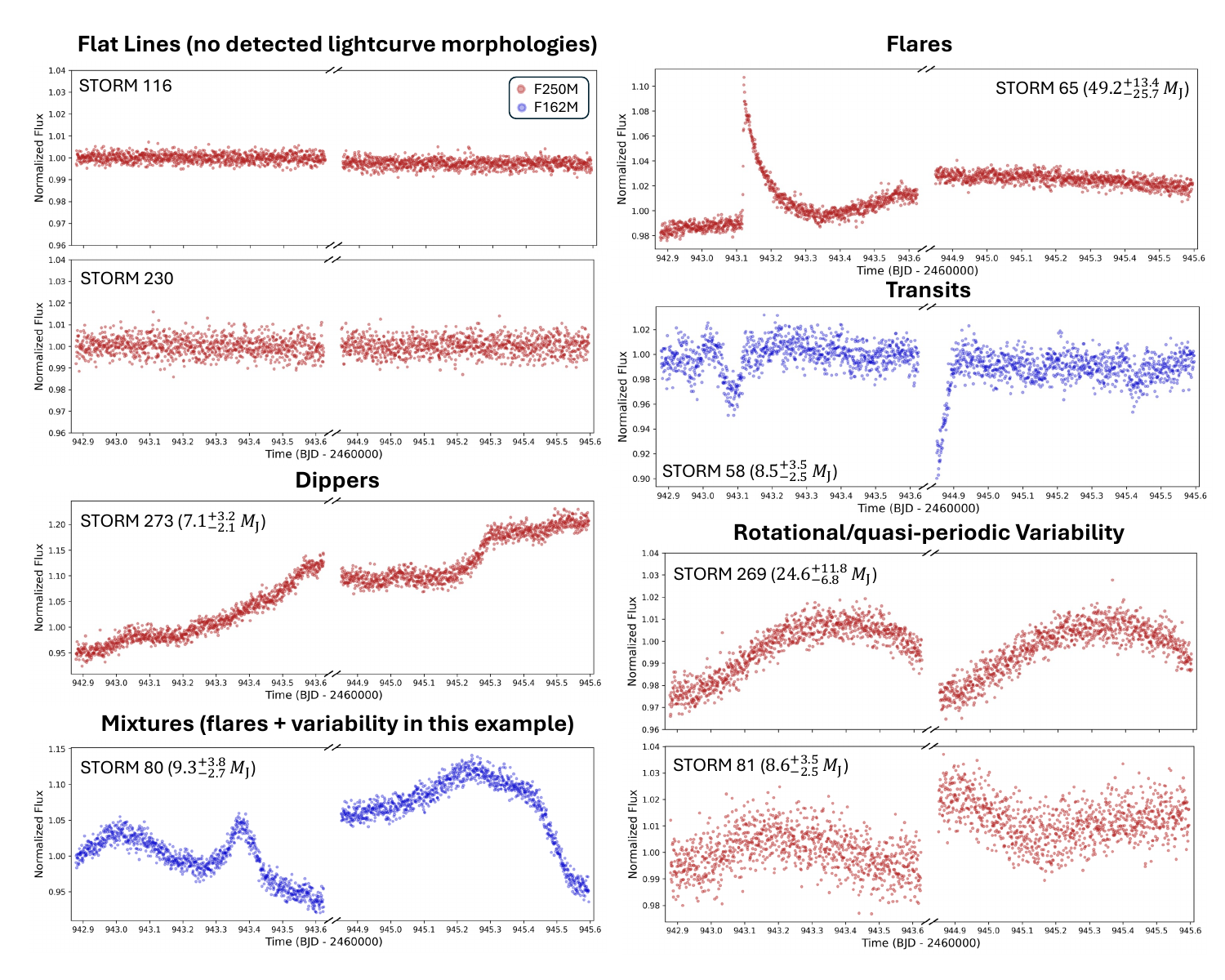}
\caption{Representative examples of the broad light curve morphology classes identified in GO~8155, including light curves with no clearly detected astrophysical variability, rotational or quasi-periodic variability, flares or bursts, dipper-like behavior, transit-like events, and mixtures of multiple phenomena. F250M measurements are shown in red and F162M measurements in blue. The classifications are not mutually exclusive, and several sources exhibit more than one type of behavior. Note the 29.5 hour gap between the two observing visits. All sources here with detected variability are likely ONC members. STORMs 116 and 230 may be dust clumps.}
\label{morphs}
\end{figure*}

After constructing the light curves, we visually inspected each usable source in each available filter and visit and assigned one or more broad morphology classifications. These included light curves with no clearly detected astrophysical variability, rotational or quasi-periodic variability, flare- or burst-like events, dipper-like occultations, transit-like events, and mixtures of multiple behaviors. Representative examples of these classes are shown in Figure~\ref{morphs}. These classifications are intentionally phenomenological: they describe the observed light curve morphology without requiring that the underlying physical mechanism be uniquely determined.

The classifications are not mutually exclusive, and many sources exhibit more than one type of behavior. Our current census indicates that more than half of the usable light curves show detectable variability \citep{Allie}. About 10 contain flare-like events \citep{Maggie}, $\sim25$ show dipper-like behavior \citep{Matson}, and a few contain transit-like events. The transit-like sample includes several single-event candidates \citep{Brooke}, as well as STORM~58 \citep{Reza,Andrew}, which exhibits multiple high-S/N exomoon transit candidate events.

In several cases, a single light curve contains multiple candidate phenomena, and the physical interpretation is not unique. 
Short flare or accretion events can resemble portions of a transit, while atmospheric variability or occultations by circumstellar or circumsubstellar material can produce isolated transit-like dips. The limited GO~8155 baseline further complicates the classification of these sources by preventing periodicity from being established for most of these events.

The diversity of the observed morphologies is itself a primary result of GO~8155. Previous ONC time-domain surveys focused predominantly on stars, with only limited reach into the brown-dwarf regime (see Section \ref{sec:oncSTuff}). GO~8155 conducts high-precision time-series monitoring across an extremely young population spanning low-mass stars, brown dwarfs, and free-floating planetary-mass objects. The flare-like events, accretion-like bursts, and dippers identified at the lowest host masses may represent the first examples of these phenomena around free-floating planetary-mass objects \citep{2018ApJ...861...76P,Moore2019}, while the transit-like events probe close-in planets and moons around some of the youngest and lowest-mass hosts yet monitored. Detailed classifications, occurrence rates, and physical interpretations are presented in the companion papers in this series.

\begin{figure*}[]
\centering
\includegraphics[width=0.86\textwidth]{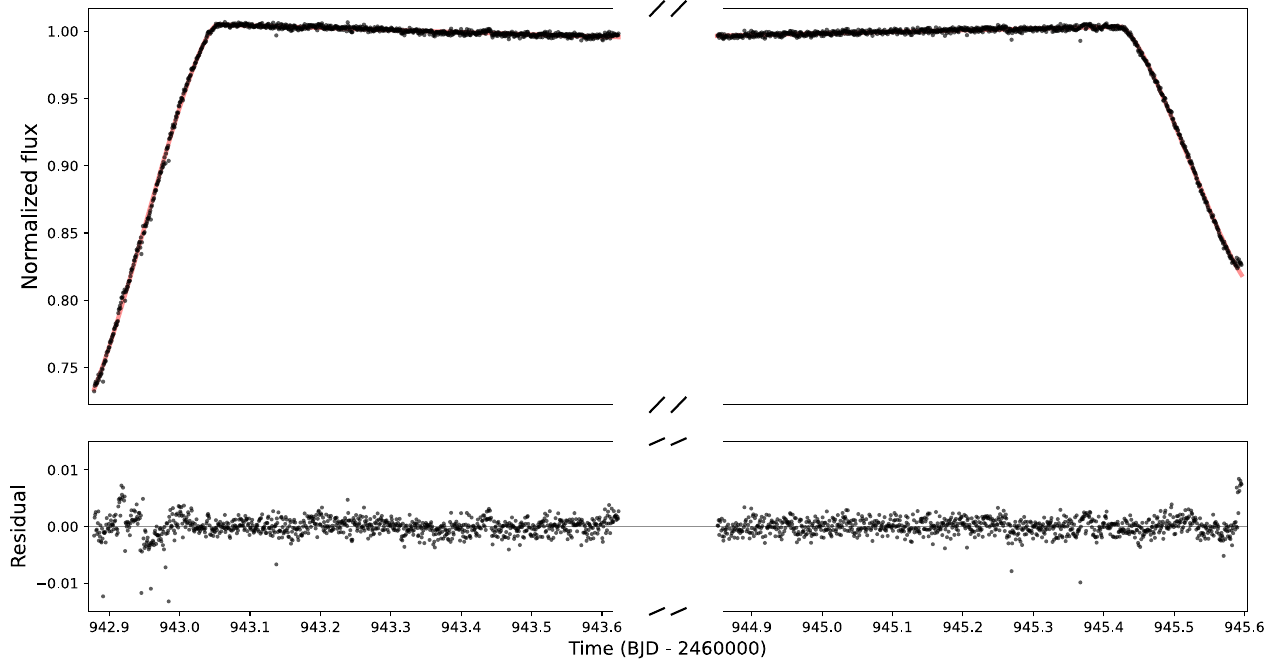}
\caption{GO~8155 F250M light curve of STORM~553 (2MASS~J05351802-0522052), a saturated source previously identified as an eclipsing binary in the ONC \citep{2015AJ....150..132R}. Black points show the corrected photometry and the lower panel shows the residuals after subtraction of a simple eclipse model. The robust point-to-point scatter, estimated from the median absolute deviation of adjacent-point differences, is 1.2~ppt (including the points during the eclipse).}
\label{fig:binary}
\end{figure*}

The source catalog, sky positions, and light curves produced by this survey are available through a Zenodo repository at \dataset[doi.org/10.5281/zenodo.24443008]{https://doi.org/10.5281/zenodo.24443008}. This initial release includes only the unsaturated-source light curves. Reduction and analysis of the saturated-source sample are ongoing. Preliminary results on the saturated sources demonstrate that high-precision time-series photometry can be recovered even when the source core is saturated. Figure~\ref{fig:binary} shows STORM~553 (2MASS~J05351802-0522052, K = 10.1\,mag), a previously known eclipsing stellar binary in the ONC \citep{2015AJ....150..132R}. Although its core is saturated throughout the GO~8155 observations, the eclipses are clearly recovered. Extraction of the saturated-source light curves requires substantially larger apertures than those described in Section~\ref{LCs}. For STORM~553, we additionally corrected three discrete flux offsets and removed 2.7\% of the measurements as local outliers, yielding a robust point-to-point scatter of 1.2\,ppt. Because roughly half of the sources in the GO~8155 field are saturated, this sample may contain substantial additional time-domain information and extend the usable survey population toward higher masses. This result is also encouraging for future Roman/WFI time-domain surveys, as Roman will employ Teledyne HgCdTe detector technology similar to that used by JWST/NIRCam \citep{2020JATIS...6d6001M}.

\section{Source Properties}
\label{sec:host_properties}

To estimate the physical properties of the sources in our light curve sample, we combine photometry from three sources: archival HST imaging, adopting the photometry from \citet{2020ApJ...896...80G}; archival JWST/NIRCam imaging from GTO~1256, for which we extract photometry as described in Section~\ref{Phot1256}; and the two-band time-series photometry obtained in GO~8155, described in Section~\ref{Phot8155}. We use the retrieval framework as a flexible model for the observed SED, rather than as a direct measurement of all physical parameters. In particular, we do not adopt the retrieval-derived masses, radii, effective temperatures, or surface gravities as final source properties. We find that those quantities are poorly constrained by photometry alone. Instead, we use the retrievals to estimate quantities more directly constrained by the photometry: the source's bolometric luminosity, line-of-sight extinction, possible IR excess, and molecular opacity diagnostics such as H$_2$O absorption. We apply this procedure only to the sources whose light curves are discussed in this paper series, comprising 57 of the total 252 unsaturated sources for which GO~8155 light curves were constructed.

Our procedure is to assemble the usable photometry, inflate the photometric uncertainties to account for inter-epoch variability, method-dependent systematics, and intrinsic source variability, fit three retrieval branches that test the effects of extinction and IR excess, compute the intrinsic photospheric luminosity from the posterior samples, and finally map those luminosities onto young evolutionary tracks over the adopted ONC age range. The resulting evolutionary-model masses, radii, effective temperatures, and surface gravities are the physical parameters reported in our catalog. We test the reliability of this luminosity-to-mass framework using two well-studied young substellar companions, YSES~1b and $\beta$~Pic~b, as described in Appendix~\ref{groundTruthing}. 

\subsection{Input Photometry}

For each source, we constructed a per-source input photometry file (as this is what our retrieval code requires) containing all usable, unsaturated photometric measurements available from archival HST imaging, archival JWST/NIRCam GTO~1256 imaging (for which we included { photometry} for both unsaturated and lightly saturated sources), and the GO~8155 time-series observations. All measurements were converted to flux-densities, $F_\nu$ in $\mu$Jy, before fitting. For measurements used in the retrieval from other catalogs that were reported as magnitudes, we converted to flux density using the appropriate filter zeropoints and propagated the corresponding magnitude uncertainties into flux-density uncertainties. 

We included a photometric point only when the source was detected, unsaturated (or lightly saturated in the case of the GTO~1256 data), and the measurement was considered reliable in a by-eye check. Many objects do not have usable archival HST measurements, and those bands are omitted when unavailable. Similarly, many sources are heavily saturated in one or more archival JWST/NIRCam imaging bands; for the uniform catalog retrievals presented here, we do not attempt to recover heavily saturated photometry in a subset of reads or treat saturated measurements/non-detections as upper/lower limits, respectively. Instead, heavily saturated or otherwise unreliable bands are excluded from the likelihood. Source-specific treatments of heavily saturated measurements or upper/lower limits are reserved for companion analyses focused on individual objects and are discussed in detail, where implemented, in other manuscripts, within this paper series.

The archival GTO~1256 and HST measurements are non-simultaneous with GO~8155 and the photometric bands are also taken sequentially. This motivates special systematic uncertainty treatment. Specifically, since
the sources are intrinsically variable, and the ONC background contains strong, spatially structured nebulosity, we expect some level of scatter between photometric measurements obtained with different methods, filters, or epochs. In practice, comparisons among several of our own photometric extractions, including aperture- and PSF-based approaches, show scatter at the level of several to ten percent, but with no clear systematic offset between methods \citep[see comparison in ][]{Reza}. We also compared a subset of our measurements to the published ONC NIRCam catalog and found them to be broadly consistent \citep{2024AJ....168..230L}. To account for these systematics, as well as astrophysical variability between epochs, we impose a minimum fractional uncertainty on every photometric point used in the retrievals. Specifically, we adopt a minimum uncertainty floor of 5\% for the retrievals. When the measured uncertainty is larger than this floor, we adopt the measured uncertainty, otherwise, we adopt the floor value. 

We inspected the input SEDs and excluded individual photometric points from the fits for a small number of sources. Fourteen sources contained a clear outlier, generally for one of three reasons: (1) the F250M aperture photometry, for which only a single dither is available because GO~8155 was obtained as a time-series observation, contained too many bad pixels to be corrected reliably using our method; (2) the matched HST photometry was notably inconsistent with the NIRCam photometry, suggesting that the source cross-match was incorrect; or (3) an F187N measurement showed an anomalously high flux. Because F187N is centered on the Paschen-$\alpha$ line (which can trace accretion in young objects but is also strong in the surrounding ONC nebulosity) we excluded this band when it was a significant outlier relative to the remainder of the SED.

These exclusions were made before running the uniform three-branch retrievals and are reflected in the number of photometric points, $N_{\rm phot}$ used for the retrieval, as reported in Table~\ref{tab:oncRetrievalResults}. In general, the affected sources were already well constrained by photometry in the remaining bands. In 10 of the 14 cases, excluding the discrepant point changed the inferred mass by less than $1\sigma$, suggesting that the mass-estimation framework is generally robust to one or two outlying photometric measurements.

\subsection{Spectral Retrieval Setup}

\begin{table*}
\centering
\caption{Uniform priors used in the ONC POSEIDON photometric retrievals.}
\label{retrievalPriors}
\begin{tabular}{lllc}
\hline
Parameter & Description & Prior & Retrieval branch \\
\hline
$\log g_{\rm cgs}$ & Surface gravity & $\mathcal{U}(3.2,\,3.7)$ & all \\
$R$ & Radius ($R_{\rm Jup}$) & $\mathcal{U}(0.7,\,15.0)$ & all \\
$T_{\rm phot}$ & $T$ at $\log_{10}P=0.5$ & $\mathcal{U}(300,\,4500)$ & all \\
$\Delta T_1$ & $\Delta T$ over $10^{-3}$--$10^{-2}$ bar & $\mathcal{U}(-500,\,1000)$ & all \\
$\Delta T_2$ & $\Delta T$ over $10^{-2}$--$10^{-1}$ bar & $\mathcal{U}(-500,\,1000)$ & all \\
$\Delta T_3$ & $\Delta T$ over $10^{-1}$--$1$ bar & $\mathcal{U}(-500,\,1500)$ & all \\
$\log_{10} X_{\rm H_2O}$ & Water abundance & $\mathcal{U}(-12,\,-2)$ & all \\
$\log_{10} X_{\rm CH_4}$ & Methane abundance & $\mathcal{U}(-12,\,-2)$ & all \\
$\log_{10} X_{\rm CO}$ & Carbon monoxide abundance & $\mathcal{U}(-12,\,-2)$ & all \\
$\log_{10} X_{\rm CO_2}$ & Carbon dioxide abundance & $\mathcal{U}(-12,\,-2)$ & all \\
$\log_{10} X_{\rm NH_3}$ & Ammonia abundance & $\mathcal{U}(-12,\,-2)$ & all \\
$A_V$ & Foreground extinction (mag) & $\mathcal{U}(0,\,20)$ & $A_V$ branches only \\
$T_{\rm disk}$ & IR Excess Blackbody $T$ (K) & $\mathcal{U}(50,\,1500)$ & disk branch only \\
$\log_{10} F_{\rm disk,4.7}$ & IR excess, anchored at 4.7 $\mu$m & $\mathcal{U}(-4,\,6)$ & disk branch only \\
\hline
\end{tabular}
\tablecomments{All priors are uniform in the listed parameter. The gas abundance priors are on $\log_{10}$ volume mixing ratios. The disk normalization is $\log_{10}(F_\nu/{\rm \mu Jy})$ at 4.7 $\mu$m. 
}
\end{table*}

We perform photometric retrievals with a custom wrapper, including extinction and empirical IR-excess components, written around \texttt{POSEIDON} \citep{MacDonald2017,MacDonald2022,MacDonald2023} for the sources whose light curves are discussed in this paper series. The retrievals are done with three uniformly implemented retrieval branches: (1) a photosphere-only model with extinction, (2) a photosphere plus empirical IR-excess model with extinction, and (3) a photosphere-only model with no extinction. Source-specific retrieval variants, such as specialized treatments of saturated photometry, upper or lower limits, or additional disk priors, are not included in the catalog (Table~\ref{tab:oncRetrievalResults}) and are described separately in the companion papers where they are used.

{ For all three branches, we assume a distance of 390\,pc to the ONC sources. Modern ground-based and Gaia parallax measurements have produced extremely precise estimates of the distance to the ONC. Reported literature values with quoted uncertainties of $\leq5$ pc include $388\pm5$ pc \citep{2017ApJ...834..142K}, $388.5\pm1.7$ pc \citep{2026A&A...708A.299D}, $389\pm3$ pc \citep{2018AJ....156...84K}, and $390\pm2$ pc \citep{2022A&A...657A.131M}. The first two measurements are from VLBA observations, while the latter two are from Gaia. These high-precision values seem to be converging within a few parsecs of 390\,pc. However, even if the adopted distance is off by 10\,pc, this would introduce only an $\sim$5\% (0.02\,dex) error in luminosity. Such an error is negligible compared to the luminosity uncertainties we quote, which are typically about an order of magnitude larger. Therefore, we adopt a fixed distance of 390\,pc and treat this level of distance uncertainty as negligible compared to other sources of error.
We }fit the available photometry in flux-density space over $0.7$--$5.0\,\mu$m, spanning the full wavelength range covered by the HST and JWST/NIRCam measurements used here. At each likelihood evaluation, the model spectrum is integrated in the same filter bandpasses as the observed photometry. It is then compared directly to the measured $F_\nu$ values in $\mu$Jy.

The baseline atmospheric model contains 30 layers uniformly spaced in log pressure from $10^{-5}$ to $10^{2}$ bar. The temperature--pressure profile is parameterized by a photospheric temperature, $T_{\rm phot}$, and three temperature-offset parameters, $\Delta T_1$, $\Delta T_2$, and $\Delta T_3$ (see Table \ref{retrievalPriors} for exact ranges). We assume an H$_2$--He dominated atmosphere and retrieve (vertically uniform) volume mixing ratios for H$_2$O, CH$_4$, CO, CO$_2$, and NH$_3$. These atmospheric species were chosen based on other retrieval studies of young directly imaged planets in a broadly similar temperature regime, such as YSES-1 b and c \citep[e.g.,][]{2026arXiv260526805D}. The gas abundances are allowed to vary over $\log_{10}(X)=-12$ to $-2$.

The extinction branches include line-of-sight extinction using the extinction curve formulation from \citet{2023ApJ...950...86G}, implemented with the \texttt{G23} model in the \texttt{dust\_extinction} package. We fix $R_V \equiv A_V/E(B-V)=3.1$ and allow $A_V$ to vary from 0 to 20 mag {( physical parameters are computed again at $R_V$ = 5.5 in Appendix \ref{Rv5p5})}. For each model, we evaluate the extinction curve at the model wavelengths and compute
\begin{equation}
    A_\lambda = A_V\,k_\lambda(R_V),
\end{equation}
where $k_\lambda(R_V) \equiv A_\lambda/A_V$ is the adopted extinction curve. The intrinsic photospheric spectrum is then attenuated according to
\begin{equation}
    F_{\lambda,\rm phot}^{\rm ext}(\lambda)=F_{\lambda,\rm phot}^{\rm int}(\lambda) 10^{-0.4A_\lambda}.
\end{equation}
In the no-extinction branch, $A_V$ is fixed to zero. The disk-inclusive branch adds an empirical blackbody IR-excess component to the extincted photospheric spectrum before computing synthetic photometry,
\begin{equation}
    F_{\lambda,\rm model}=F_{\lambda,\rm phot}^{\rm ext}+F_{\lambda,\rm disk}.
\end{equation}
This excess component is a blackbody parameterized by a temperature, $T_{\rm disk}$, and a flux-density normalization, $\log_{10}F_{\rm disk,4.7}$, defined at 4.7~$\mu$m in $\mu$Jy. 

The full set of fitted parameters, prior ranges, and the retrieval branches in which each parameter appears is given in Table~\ref{retrievalPriors}. All priors are uniform for the quantities listed in that table. We run each retrieval with nested sampling using $N_{\rm live}=400$ live points and a precision of $\Delta\ln Z=0.05$. The posterior samples from each branch are then used to compute the source bolometric luminosities as described below.

\begin{longrotatetable}
\begin{deluxetable}{lcccccccccccccc}
\tabletypesize{\scriptsize}
\setlength{\tabcolsep}{4pt}
\tablewidth{0pt}
\tablecaption{Selected ONC photometry, retrieval, and evolutionary-model results for all sources within this paper series.
\label{tab:oncRetrievalResults}}
\tablehead{
\multicolumn{3}{c|}{Source} & \multicolumn{6}{c|}{Selected Photometry} & \multicolumn{3}{c|}{Retrieved parameters} & \multicolumn{3}{c}{Evolutionary-model parameters} \\
\colhead{Name} &
\colhead{R.A.} &
\colhead{Decl.} &
\colhead{F162M} &
\colhead{F212N} &
\colhead{F250M} &
\colhead{F300M} &
\colhead{F470N} &
\colhead{$N_{\rm phot}$} &
\colhead{$\log L_{\rm bol}$} &
\colhead{$A_V$} &
\colhead{$\log_{10} X_{\rm H_2O}$} &
\colhead{$R$} &
\colhead{$T_{\rm eff}$} &
\colhead{$M$} \\
\colhead{} &
\colhead{(deg)} &
\colhead{(deg)} &
\colhead{($\mu$Jy)} &
\colhead{($\mu$Jy)} &
\colhead{($\mu$Jy)} &
\colhead{($\mu$Jy)} &
\colhead{($\mu$Jy)} &
\colhead{} &
\colhead{($L_\odot$)} &
\colhead{(mag)} &
\colhead{} &
\colhead{($R_{\rm Jup}$)} &
\colhead{(K)} &
\colhead{($M_{\rm Jup}$)}
}
\startdata
STORM\_054 & 83.821120 & -5.385808 & $10.0\pm0.2$ & $27.0\pm1.4$ & $29.9\pm1.5$ & $25.1\pm2.5$ & -- & 6 & $-2.86^{+0.82}_{-0.73}$ & $16.5^{+2.8}_{-4.1}$ & $-2.7^{+0.6}_{-1.3}$ & $2.3^{+0.7}_{-0.5}$ & $2267^{+223}_{-539}$ & $8.7^{+6.3}_{-4.8}$ \\
STORM\_055 & 83.818996 & -5.381567 & $180\pm9$ & -- & $362\pm18$ & $138\pm7$ & $284\pm14$ & 10 & $-2.27^{+0.88}_{-0.28}$ & $4.8^{+3.1}_{-3.1}$ & $-7.0^{+2.5}_{-4.5}$ & $3.6^{+3.1}_{-0.7}$ & $2585^{+271}_{-124}$ & $20.2^{+40.5}_{-6.6}$ \\
STORM\_057 & 83.820375 & -5.393912 & $158\pm3$ & $190\pm10$ & $176\pm9$ & $188\pm35$ & $334\pm17$ & 8 & $-1.75^{+0.73}_{-0.77}$ & $9.4^{+2.4}_{-3.6}$ & $-4.7^{+1.6}_{-5.7}$ & $5.5^{+4.1}_{-2.6}$ & $2795^{+137}_{-321}$ & $45.7^{+57.5}_{-31.4}$ \\
STORM\_058$^\dagger$ & 83.816896 & -5.391870 & $51.4\pm1.0$ & $69.7\pm3.5$ & $58.6\pm2.9$ & $46.1\pm7.1$ & $89.9\pm4.5$ & 8 & $-3.17^{+0.66}_{-0.08}$ & $3.6^{+5.2}_{-3.2}$ & $-3.9^{+0.4}_{-0.2}$ & $2.1^{+0.3}_{-0.1}$ & $2035^{+283}_{-53}$ & $6.8^{+2.8}_{-2.6}$ \\
STORM\_059 & 83.821384 & -5.390262 & $58.0\pm2.9$ & -- & $86.2\pm4.3$ & $68.1\pm8.3$ & -- & 3 & $-2.38^{+0.43}_{-0.79}$ & $9.2^{+3.2}_{-3.9}$ & $-6.7^{+3.5}_{-3.6}$ & $3.3^{+0.2}_{-1.2}$ & $2517^{+87}_{-435}$ & $14.4^{+9.0}_{-8.0}$ \\
STORM\_060 & 83.818350 & -5.386470 & $470\pm44$ & $593\pm30$ & -- & $732\pm49$ & $608\pm30$ & 11 & $-2.20^{+0.49}_{-0.03}$ & $3.0^{+4.1}_{-2.9}$ & $-9.2^{+1.9}_{-1.9}$ & $3.9^{+1.2}_{-0.3}$ & $2660^{+116}_{-107}$ & $28.8^{+12.6}_{-11.4}$ \\
STORM\_061 & 83.816977 & -5.390114 & $1592\pm80$ & $1483\pm74$ & $1724\pm86$ & -- & $2560\pm128$ & 4 & $-1.05^{+0.48}_{-0.66}$ & $7.7^{+4.2}_{-6.2}$ & $-7.3^{+4.7}_{-3.4}$ & $11.0^{+3.5}_{-4.3}$ & $2975^{+212}_{-122}$ & $122.5^{+72.3}_{-62.5}$ \\
STORM\_062 & 83.817352 & -5.386388 & $80.7\pm1.7$ & $113\pm6$ & $123\pm6$ & $65.4\pm10.8$ & $144\pm9$ & 8 & $-1.96^{+0.46}_{-0.94}$ & $8.2^{+2.6}_{-2.7}$ & $-7.5^{+4.8}_{-3.7}$ & $4.6^{+1.0}_{-2.3}$ & $2696^{+104}_{-432}$ & $32.4^{+14.5}_{-23.7}$ \\
STORM\_063 & 83.814071 & -5.390534 & $10.2\pm0.4$ & $37.8\pm1.9$ & $54.9\pm2.7$ & -- & -- & 4 & $-2.95^{+0.44}_{-0.32}$ & $12.1^{+7.1}_{-7.7}$ & $-9.0^{+6.1}_{-2.2}$ & $2.2^{+0.3}_{-0.2}$ & $2205^{+206}_{-139}$ & $8.2^{+3.2}_{-2.7}$ \\
STORM\_064 & 83.813992 & -5.389272 & $275\pm5$ & $331\pm17$ & $311\pm16$ & $433\pm41$ & $485\pm24$ & 10 & $-1.89^{+0.50}_{-0.52}$ & $6.9^{+2.5}_{-2.2}$ & $-3.0^{+0.3}_{-0.8}$ & $4.9^{+1.7}_{-1.7}$ & $2748^{+104}_{-230}$ & $37.2^{+22.6}_{-20.7}$ \\
STORM\_065 & 83.813563 & -5.397141 & $654\pm33$ & $618\pm31$ & -- & $504\pm36$ & $697\pm35$ & 12 & $-1.58^{+0.54}_{-0.61}$ & $6.0^{+2.6}_{-6.0}$ & $-3.4^{+2.1}_{-0.7}$ & $6.5^{+0.5}_{-2.7}$ & $2753^{+113}_{-128}$ & $49.2^{+13.4}_{-25.7}$ \\
STORM\_066 & 83.813239 & -5.384698 & $242\pm4$ & $276\pm14$ & $259\pm13$ & $241\pm19$ & $277\pm14$ & 11 & $-2.16^{+0.59}_{-0.37}$ & $5.8^{+2.3}_{-2.5}$ & $-2.7^{+0.3}_{-1.5}$ & $3.9^{+0.9}_{-1.0}$ & $2632^{+104}_{-164}$ & $24.3^{+11.0}_{-10.3}$ \\
STORM\_067 & 83.812818 & -5.389785 & $475\pm13$ & $623\pm31$ & -- & $698\pm43$ & $727\pm36$ & 11 & $-2.15^{+0.11}_{-0.15}$ & $2.3^{+0.6}_{-0.8}$ & $-9.7^{+1.7}_{-1.6}$ & $3.9^{+0.3}_{-0.4}$ & $2641^{+63}_{-74}$ & $25.0^{+6.2}_{-6.3}$ \\
STORM\_068 & 83.812493 & -5.387289 & $213\pm5$ & $626\pm31$ & $744\pm37$ & -- & $4980\pm255$ & 10 & $-1.95^{+0.75}_{-0.14}$ & $7.4^{+9.2}_{-3.9}$ & $-8.1^{+2.9}_{-2.8}$ & $4.7^{+0.4}_{-0.5}$ & $2724^{+46}_{-100}$ & $33.5^{+6.4}_{-8.4}$ \\
STORM\_069 & 83.811716 & -5.384657 & $1675\pm84$ & $1754\pm88$ & $1895\pm95$ & -- & $2230\pm111$ & 10 & $-1.10^{+0.66}_{-0.59}$ & $6.4^{+2.4}_{-2.2}$ & $-3.4^{+0.6}_{-4.9}$ & $10.5^{+2.8}_{-4.6}$ & $2957^{+143}_{-140}$ & $115.9^{+48.2}_{-65.1}$ \\
STORM\_070 & 83.808960 & -5.383660 & $316\pm16$ & -- & $595\pm30$ & -- & $1217\pm61$ & 3 & $-1.52^{+0.56}_{-0.77}$ & $10.3^{+4.5}_{-6.4}$ & $-7.5^{+3.4}_{-3.1}$ & $6.9^{+0.5}_{-3.2}$ & $2789^{+102}_{-183}$ & $58.5^{+12.8}_{-36.8}$ \\
STORM\_071 & 83.807754 & -5.393014 & $386\pm16$ & $447\pm22$ & $274\pm14$ & $325\pm16$ & $380\pm19$ & 14 & $-2.14^{+0.12}_{-0.25}$ & $3.1^{+1.1}_{-1.2}$ & $-4.6^{+0.2}_{-0.3}$ & $3.8^{+0.4}_{-0.5}$ & $2604^{+102}_{-79}$ & $23.5^{+7.9}_{-6.6}$ \\
STORM\_072 & 83.805244 & -5.389658 & $419\pm23$ & -- & $336\pm17$ & $437\pm22$ & $639\pm32$ & 14 & $-2.36^{+0.01}_{-0.09}$ & $0.1^{+0.2}_{-0.1}$ & $-8.4^{+1.7}_{-2.7}$ & $3.2^{+0.3}_{-0.0}$ & $2535^{+77}_{-37}$ & $17.4^{+6.7}_{-4.0}$ \\
STORM\_074 & 83.807792 & -5.385195 & $52.2\pm1.4$ & $134\pm7$ & $251\pm13$ & $185\pm9$ & $482\pm24$ & 10 & $-1.99^{+0.09}_{-0.77}$ & $18.5^{+1.0}_{-1.6}$ & $-4.3^{+0.7}_{-0.3}$ & $4.4^{+0.4}_{-2.0}$ & $2618^{+138}_{-263}$ & $24.3^{+13.7}_{-14.1}$ \\
STORM\_075 & 83.805416 & -5.386336 & $5.14\pm0.13$ & $38.7\pm1.9$ & $112\pm6$ & $51.1\pm2.6$ & $546\pm27$ & 10 & $-2.78^{+0.20}_{-0.31}$ & $17.8^{+2.1}_{-5.9}$ & $-7.0^{+2.1}_{-4.5}$ & $2.4^{+0.3}_{-0.3}$ & $2332^{+111}_{-228}$ & $9.4^{+4.4}_{-2.7}$ \\
STORM\_076 & 83.808496 & -5.395047 & $13.7\pm0.3$ & $21.5\pm1.1$ & $17.9\pm0.9$ & $16.5\pm1.0$ & -- & 9 & $-3.43^{+0.41}_{-0.39}$ & $7.3^{+3.7}_{-4.2}$ & $-3.7^{+1.2}_{-0.5}$ & $1.9^{+0.1}_{-0.2}$ & $1821^{+133}_{-283}$ & $4.3^{+2.0}_{-1.3}$ \\
STORM\_078 & 83.806660 & -5.394732 & $4.81\pm0.17$ & $5.47\pm0.73$ & $1.84\pm0.17$ & -- & -- & 6 & $-3.62^{+0.24}_{-0.71}$ & $5.7^{+2.6}_{-3.2}$ & $-3.7^{+0.7}_{-0.7}$ & $1.8^{+0.1}_{-0.2}$ & $1676^{+128}_{-481}$ & $2.9^{+2.3}_{-1.2}$ \\
STORM\_079 & 83.807522 & -5.396420 & $31.4\pm1.8$ & -- & $51.9\pm2.6$ & $30.9\pm1.5$ & -- & 8 & $-2.93^{+0.48}_{-0.49}$ & $9.2^{+2.7}_{-3.8}$ & $-4.1^{+0.3}_{-0.3}$ & $2.3^{+0.4}_{-0.4}$ & $2216^{+209}_{-366}$ & $8.0^{+3.9}_{-3.4}$ \\
STORM\_080 & 83.806919 & -5.396878 & $53.7\pm0.5$ & $77.6\pm3.9$ & $65.9\pm3.3$ & $73.0\pm3.6$ & $135\pm7$ & 12 & $-2.82^{+0.30}_{-0.20}$ & $5.4^{+2.5}_{-2.2}$ & $-4.6^{+1.0}_{-5.7}$ & $2.4^{+0.2}_{-0.2}$ & $2294^{+76}_{-131}$ & $9.3^{+3.8}_{-2.7}$ \\
STORM\_081 & 83.810516 & -5.394930 & $52.7\pm0.8$ & $108\pm5$ & $157\pm8$ & $102\pm11$ & $365\pm18$ & 9 & $-2.88^{+0.13}_{-0.04}$ & $2.5^{+2.7}_{-1.7}$ & $-4.4^{+0.4}_{-0.2}$ & $2.3^{+0.1}_{-0.1}$ & $2258^{+66}_{-58}$ & $8.6^{+3.5}_{-2.5}$ \\
STORM\_083 & 83.815431 & -5.394969 & $100\pm1$ & $578\pm29$ & $504\pm25$ & $525\pm51$ & $1556\pm78$ & 8 & $-1.84^{+0.10}_{-0.52}$ & $17.7^{+1.2}_{-1.3}$ & $-9.1^{+2.5}_{-2.3}$ & $5.1^{+0.5}_{-1.7}$ & $2671^{+127}_{-128}$ & $31.9^{+13.3}_{-14.1}$ \\
STORM\_084 & 83.812574 & -5.394304 & $199\pm5$ & $269\pm13$ & $273\pm14$ & -- & $376\pm19$ & 8 & $-2.46^{+0.16}_{-0.10}$ & $1.9^{+2.2}_{-1.4}$ & $-4.0^{+0.3}_{-0.3}$ & $3.0^{+0.2}_{-0.1}$ & $2491^{+81}_{-32}$ & $15.1^{+6.0}_{-3.7}$ \\
STORM\_085 & 83.816104 & -5.394529 & $5.72\pm0.28$ & $27.6\pm1.4$ & $27.9\pm1.4$ & -- & $57.5\pm6.0$ & 5 & $-3.08^{+0.35}_{-0.52}$ & $16.7^{+2.4}_{-5.3}$ & $-7.7^{+5.5}_{-3.6}$ & $2.1^{+0.1}_{-0.3}$ & $2100^{+119}_{-364}$ & $5.6^{+3.7}_{-1.7}$ \\
STORM\_086 & 83.807060 & -5.382288 & $6.73\pm0.18$ & $463\pm23$ & -- & -- & -- & 4 & $-2.70^{+0.12}_{-2.05}$ & $6.4^{+11.2}_{-6.1}$ & $-4.5^{+0.9}_{-5.4}$ & $2.5^{+0.2}_{-0.9}$ & $2353^{+85}_{-998}$ & $8.5^{+6.5}_{-6.2}$ \\
STORM\_087 & 83.812436 & -5.397982 & $43.5\pm2.2$ & -- & $93.2\pm4.7$ & -- & -- & 2 & $-2.55^{+0.62}_{-0.62}$ & $11.4^{+4.5}_{-5.2}$ & $-6.5^{+3.6}_{-4.1}$ & $2.9^{+0.8}_{-0.7}$ & $2458^{+145}_{-364}$ & $13.5^{+7.9}_{-6.9}$ \\
STORM\_121 & 83.811183 & -5.377261 & $495\pm18$ & $804\pm40$ & -- & -- & -- & 10 & $-1.25^{+0.13}_{-0.83}$ & $5.4^{+0.5}_{-5.4}$ & $-5.4^{+2.7}_{-5.0}$ & $8.9^{+0.7}_{-4.6}$ & $2837^{+113}_{-161}$ & $81.5^{+18.0}_{-53.3}$ \\
STORM\_123 & 83.811315 & -5.376513 & -- & $998\pm50$ & -- & -- & -- & 8 & $-1.23^{+0.18}_{-0.74}$ & $8.4^{+1.2}_{-1.5}$ & $-4.3^{+1.4}_{-0.5}$ & $9.0^{+0.8}_{-4.3}$ & $2837^{+135}_{-106}$ & $83.6^{+23.6}_{-49.0}$ \\
STORM\_129 & 83.811731 & -5.373086 & -- & $1391\pm70$ & $806\pm40$ & -- & -- & 9 & $-1.85^{+0.91}_{-0.07}$ & $0.8^{+7.5}_{-0.8}$ & $-7.1^{+3.2}_{-3.6}$ & $5.2^{+5.8}_{-0.4}$ & $2779^{+197}_{-129}$ & $41.2^{+81.8}_{-12.3}$ \\
STORM\_187 & 83.817370 & -5.369792 & $91.4\pm0.4$ & $229\pm11$ & $318\pm16$ & $261\pm13$ & $823\pm41$ & 9 & $-2.04^{+0.50}_{-0.58}$ & $9.3^{+2.7}_{-3.4}$ & $-6.8^{+2.7}_{-4.2}$ & $4.3^{+1.0}_{-1.6}$ & $2667^{+117}_{-229}$ & $29.2^{+13.8}_{-16.7}$ \\
STORM\_194 & 83.819828 & -5.366283 & -- & -- & -- & $160\pm8$ & $8498\pm425$ & 2 & $-2.50^{+0.98}_{-0.54}$ & $14.0^{+5.7}_{-10.6}$ & $-8.1^{+4.6}_{-2.9}$ & $3.0^{+3.0}_{-0.2}$ & $2495^{+324}_{-53}$ & $17.6^{+33.8}_{-7.0}$ \\
STORM\_196 & 83.821359 & -5.369988 & $476\pm24$ & $648\pm32$ & -- & $764\pm38$ & $1008\pm50$ & 12 & $-1.92^{+1.10}_{-0.26}$ & $3.9^{+7.0}_{-3.9}$ & $-3.9^{+1.6}_{-5.8}$ & $4.8^{+7.0}_{-0.8}$ & $2736^{+275}_{-104}$ & $35.3^{+100.5}_{-9.6}$ \\
STORM\_197 & 83.819881 & -5.369905 & $177\pm9$ & $415\pm21$ & -- & $531\pm46$ & $814\pm41$ & 8 & $-1.85^{+0.55}_{-0.57}$ & $12.6^{+6.4}_{-12.6}$ & $-4.3^{+1.0}_{-6.6}$ & $5.1^{+1.8}_{-1.9}$ & $2755^{+111}_{-242}$ & $39.6^{+24.1}_{-23.4}$ \\
STORM\_198 & 83.820473 & -5.369004 & -- & -- & $42.2\pm2.1$ & $6.05\pm0.40$ & -- & 3 & $-2.93^{+0.16}_{-0.18}$ & $1.7^{+2.3}_{-1.3}$ & $-8.9^{+2.4}_{-2.2}$ & $2.3^{+0.1}_{-0.1}$ & $2217^{+64}_{-56}$ & $8.0^{+3.3}_{-2.4}$ \\
STORM\_199 & 83.819371 & -5.372204 & $1.54\pm0.04$ & $40.5\pm2.0$ & $140\pm7$ & $130\pm6$ & $1135\pm57$ & 6 & $-2.61^{+0.11}_{-0.12}$ & $11.1^{+5.0}_{-6.1}$ & $-9.6^{+2.0}_{-1.7}$ & $2.7^{+0.1}_{-0.2}$ & $2434^{+41}_{-60}$ & $12.4^{+4.4}_{-3.4}$ \\
STORM\_201 & 83.814911 & -5.371833 & -- & -- & $121\pm6$ & $50.2\pm2.5$ & $8569\pm428$ & 3 & $-2.30^{+0.58}_{-0.31}$ & $7.5^{+8.7}_{-6.0}$ & $-8.5^{+2.8}_{-2.9}$ & $3.6^{+1.3}_{-0.3}$ & $2631^{+111}_{-106}$ & $25.6^{+10.7}_{-10.5}$ \\
STORM\_215 & 83.814159 & -5.377771 & -- & -- & $315\pm16$ & $1155\pm171$ & -- & 3 & $-3.01^{+1.18}_{-2.22}$ & $17.3^{+2.7}_{-8.7}$ & $-9.8^{+5.5}_{-1.6}$ & $2.2^{+2.8}_{-0.6}$ & $2153^{+598}_{-854}$ & $7.2^{+30.4}_{-5.1}$ \\
STORM\_222 & 83.816095 & -5.377264 & -- & $281\pm14$ & $210\pm10$ & $23.7\pm2.1$ & -- & 4 & $-2.85^{+0.57}_{-0.23}$ & $5.8^{+5.1}_{-4.9}$ & $-2.1^{+0.0}_{-0.1}$ & $2.3^{+0.4}_{-0.2}$ & $2277^{+159}_{-128}$ & $9.0^{+3.5}_{-2.7}$ \\
STORM\_241 & 83.823942 & -5.394753 & $494\pm31$ & $635\pm32$ & $227\pm11$ & -- & $600\pm30$ & 12 & $-1.31^{+0.12}_{-0.76}$ & $4.0^{+0.5}_{-0.4}$ & $-7.7^{+5.2}_{-3.1}$ & $8.5^{+0.4}_{-4.2}$ & $2834^{+95}_{-156}$ & $76.7^{+11.6}_{-48.3}$ \\
STORM\_243 & 83.825872 & -5.396211 & -- & $950\pm47$ & -- & $631\pm40$ & $493\pm25$ & 8 & $-1.66^{+0.23}_{-0.35}$ & $3.9^{+1.4}_{-1.7}$ & $-4.4^{+0.3}_{-0.2}$ & $6.0^{+0.4}_{-1.6}$ & $2752^{+92}_{-50}$ & $46.0^{+11.7}_{-15.3}$ \\
STORM\_244 & 83.827224 & -5.396594 & $267\pm5$ & $327\pm16$ & $293\pm15$ & $306\pm15$ & $414\pm21$ & 16 & $-1.67^{+0.41}_{-0.75}$ & $5.9^{+1.2}_{-0.9}$ & $-6.8^{+4.1}_{-3.8}$ & $6.0^{+1.3}_{-2.8}$ & $2774^{+109}_{-267}$ & $51.0^{+18.1}_{-35.1}$ \\
STORM\_246 & 83.833354 & -5.391344 & $183\pm3$ & $162\pm8$ & $172\pm9$ & $139\pm10$ & $198\pm10$ & 15 & $-2.24^{+0.32}_{-0.49}$ & $6.3^{+1.8}_{-3.7}$ & $-4.2^{+0.2}_{-0.2}$ & $3.6^{+0.7}_{-1.1}$ & $2599^{+89}_{-229}$ & $21.2^{+8.3}_{-10.7}$ \\
STORM\_248 & 83.835183 & -5.385939 & $10.4\pm0.1$ & $21.5\pm1.1$ & $24.1\pm1.2$ & $20.4\pm1.0$ & $21.2\pm2.1$ & 13 & $-3.76^{+0.74}_{-0.05}$ & $6.6^{+8.7}_{-6.3}$ & $-6.6^{+2.0}_{-4.6}$ & $1.8^{+0.2}_{-0.1}$ & $1571^{+376}_{-32}$ & $3.6^{+1.6}_{-1.5}$ \\
STORM\_249 & 83.833897 & -5.384590 & $249\pm6$ & $420\pm21$ & $292\pm15$ & $347\pm17$ & $467\pm23$ & 14 & $-2.51^{+0.89}_{-0.04}$ & $5.9^{+6.3}_{-5.7}$ & $-3.0^{+0.3}_{-1.4}$ & $3.0^{+2.8}_{-0.2}$ & $2524^{+284}_{-89}$ & $18.9^{+29.7}_{-8.4}$ \\
STORM\_253 & 83.837540 & -5.364532 & $215\pm3$ & $268\pm13$ & $156\pm8$ & $184\pm28$ & $234\pm12$ & 15 & $-2.55^{+0.15}_{-0.10}$ & $1.4^{+1.3}_{-1.0}$ & $-2.4^{+0.2}_{-0.2}$ & $2.8^{+0.2}_{-0.2}$ & $2452^{+60}_{-41}$ & $13.4^{+5.0}_{-3.6}$ \\
STORM\_256 & 83.838680 & -5.369182 & $82.7\pm0.9$ & $134\pm7$ & $132\pm7$ & $147\pm7$ & $202\pm10$ & 17 & $-1.99^{+0.27}_{-0.86}$ & $7.1^{+1.2}_{-7.1}$ & $-6.9^{+3.1}_{-4.2}$ & $4.5^{+0.3}_{-2.1}$ & $2629^{+125}_{-350}$ & $25.9^{+11.9}_{-17.0}$ \\
STORM\_264 & 83.825100 & -5.371701 & $166\pm1$ & $310\pm15$ & $307\pm15$ & $531\pm27$ & $996\pm50$ & 9 & $-2.44^{+0.48}_{-0.06}$ & $4.0^{+4.9}_{-3.8}$ & $-4.3^{+0.3}_{-0.5}$ & $3.1^{+1.0}_{-0.2}$ & $2556^{+104}_{-75}$ & $19.7^{+7.0}_{-8.2}$ \\
STORM\_265 & 83.826239 & -5.363724 & $240\pm3$ & $295\pm15$ & $237\pm12$ & $184\pm21$ & $261\pm13$ & 13 & $-2.36^{+0.20}_{-0.20}$ & $2.9^{+1.2}_{-1.9}$ & $-8.3^{+3.9}_{-3.0}$ & $3.3^{+0.3}_{-0.5}$ & $2536^{+77}_{-79}$ & $17.5^{+6.7}_{-4.1}$ \\
STORM\_269 & 83.823230 & -5.374397 & $423\pm16$ & $462\pm23$ & $206\pm10$ & $274\pm18$ & $208\pm10$ & 15 & $-2.03^{+0.12}_{-0.34}$ & $3.6^{+0.8}_{-3.6}$ & $-5.0^{+0.3}_{-0.3}$ & $4.4^{+0.3}_{-1.0}$ & $2620^{+124}_{-78}$ & $24.6^{+11.8}_{-6.8}$ \\
STORM\_273 & 83.820283 & -5.376109 & $11.9\pm0.5$ & $40.0\pm2.0$ & -- & $42.4\pm2.1$ & $142\pm7$ & 8 & $-3.00^{+0.17}_{-0.34}$ & $12.1^{+3.9}_{-12.1}$ & $-4.0^{+1.9}_{-6.1}$ & $2.1^{+0.2}_{-0.1}$ & $2126^{+96}_{-222}$ & $7.1^{+3.2}_{-2.1}$ \\
STORM\_279 & 83.836000 & -5.378106 & $340\pm8$ & $481\pm24$ & $286\pm14$ & $522\pm39$ & $905\pm45$ & 15 & $-2.31^{+0.52}_{-0.06}$ & $0.9^{+6.9}_{-0.9}$ & $-3.6^{+0.2}_{-5.2}$ & $3.4^{+1.4}_{-0.2}$ & $2610^{+127}_{-91}$ & $24.0^{+11.6}_{-9.3}$ \\
STORM\_280 & 83.837986 & -5.380601 & $177\pm5$ & $251\pm13$ & $207\pm10$ & $161\pm16$ & $177\pm9$ & 15 & $-2.02^{+0.19}_{-0.70}$ & $8.7^{+1.4}_{-8.7}$ & $-4.1^{+0.2}_{-0.2}$ & $4.4^{+0.3}_{-1.9}$ & $2624^{+120}_{-246}$ & $25.2^{+11.3}_{-14.5}$ \\
STORM\_298 & 83.827434 & -5.375276 & -- & $2531\pm127$ & -- & -- & $2292\pm115$ & 9 & $-0.84^{+0.29}_{-0.75}$ & $7.2^{+1.2}_{-7.2}$ & $-4.6^{+1.5}_{-4.3}$ & $12.1^{+2.2}_{-5.5}$ & $3083^{+231}_{-229}$ & $158.7^{+102.8}_{-98.6}$ \\
\enddata
\vspace{3mm}

$^\dagger$A more precise fit in \cite{Andrew} gives a mass of $8.5^{+3.5}_{-2.5}$\,M$_{\rm Jup}$ for STORM 58.

\tablecomments{
The table lists selected photometry, adopted ONC-source retrieval results, and evolutionary-model quantities for the sources included in this paper series (this includes only 57 of the $\sim500$ in our field of view).
A photometric value is listed only when that filter was included in the retrieval for that source (some F250M values are excluded; see text for details).
The photometric uncertainties include a 5\% minimum error floor.
$N_{\rm phot}$ is the number of photometric points used across the retrieval branches.
The $\log L_{\rm bol}$, $A_V$, and $\log_{10}X_{\rm H_2O}$ values are from the spectral retrievals.
Masses, effective temperatures, and radii are inferred from the retrieved photospheric luminosities using the evolutionary-model analysis over the adopted ONC age grid (0.5-2\,Myr).
The quoted uncertainties on the evolutionary-model quantities follow the ONC adopted-table convention: the central value is the median of the relevant branch/age median values, and the lower and upper uncertainties are set by the second-lowest and second-highest median values. R.A. and Decl. are the GTO~1256 coordinates; the R.A. and Decl. values in GO~8155 are not precisely calibrated and are all offset in the MAST products by $\sim$1$^{\prime\prime}$.
}
\end{deluxetable}
\end{longrotatetable}

\subsection{Bolometric Luminosities}

For each retrieval branch, we compute a posterior distribution for the source's photospheric bolometric luminosity. The retrieval likelihood is evaluated only over the observed photometric bands, which span $\sim0.7$--$5.3\,\mu$m and typically contain the majority, but not all, of the source flux. For the temperatures of the sources considered here, this observed wavelength range generally samples about 80--90\% of the photospheric bolometric output. To estimate the total source luminosity, we therefore use the fitted atmospheric model to interpolate between the observed bands and extrapolate beyond the photometric wavelength range.

For each posterior sample, we reevaluate the intrinsic photospheric model spectrum using the sampled atmospheric parameters and radius scaling. We remove the effects of foreground extinction and exclude any empirical disk/IR-excess component before performing the source luminosity calculation. Thus, the luminosity reported here is the luminosity of the fitted photosphere of the source only, not the luminosity of the total observed SED. We then integrate the intrinsic photospheric flux density over a broader wavelength range, $0.2$--$20\,\mu$m, chosen to capture essentially all of the model photospheric flux for the relevant posterior solutions:
\begin{equation}
    L_{\rm bol} = 4\pi d^2 \int_{0.2\,\mu{\rm m}}^{20\,\mu{\rm m}} F_{\lambda,{\rm phot}}^{\rm int}(\lambda)\,d\lambda,
\end{equation}
where $F_{\lambda,{\rm phot}}^{\rm int}$ is the unextincted intrinsic photospheric model flux density observed with JWST/HST and $d=390$ pc is the adopted ONC distance. We then report $\log_{10}(L_{\rm bol}/L_\odot)$ for each posterior sample. This wavelength range includes the dominant flux for the temperature of sources considered within our sample while avoiding dependence on poorly constrained extrapolation far outside the observed NIR bands.

Because this luminosity calculation depends on the fitted atmospheric model, we treat $L_{\rm bol}$ as an estimate dependent on the model rather than a direct observable. We track the model dependence by computing luminosities separately for each of the 3 uniform retrieval branches (the extinction only photospheric branch, extinction + IR excess branch, and the no extinction branch). In the disk inclusive branch, the IR excess is allowed to improve the fit to long-wavelength photometry, but we do not include the disk component when computing the bolometric luminosity, $L_{\rm bol}$.

For each branch, we summarize the luminosity posterior using the median and 16th--84th percentile range. The adopted catalog value combines the three branch-level results using the convention that the central value is the median of the branch medians, and the quoted uncertainty range spans the branch-level 16th--84th percentile intervals. Sources for which different retrieval branches imply substantially different luminosities are therefore assigned broader luminosity and evolutionary-model uncertainties as their true bolometric luminosities are poorly constrained.

In addition to $\log_{10}(L_{\rm bol}/L_\odot)$, Table~\ref{tab:oncRetrievalResults} reports the retrieved line-of-sight extinction, $A_V$, and water abundance, $\log_{10}X_{\rm H_2O}$. We include these quantities because they are what is most directly constrained by the retrievals and the available photometry. Notably, $A_V$ captures the reddening of the SED and H$_2$O absorption is constrained by several filters covering the NIR water opacity features. Photometric measurements of these broad H$_2$O features have previously been used to identify and characterize young low-mass stars and brown dwarfs with both HST/NICMOS narrow-band imaging and ground-based medium-band photometry \citep{2000ApJ...541..977N,2020PASP..132j4401A}. For the best-sampled sources in our survey, the broad HST and JWST filter coverage helps separate the effects of water absorption, extinction, and the overall SED shape (e.g., Figure~\ref{fig:SEDexamples}). We do not report the empirical disk/excess fraction in the overview catalog, because it is often weakly constrained, especially for sources with few photometric points or without a long-wavelength constraint such as F470N. However, we do note that although poorly constrained, many of the sources, including the planetary-mass objects, do favor models that tend to include IR excess. This may be an indication that disks/IR-excess around many objects, including the lowest mass ones, are common at this age, but generally follow-up observations will be required to determine if this is indeed the case. However, we do include some discussion of disks and IR excess in specific cases within this paper series. 

We also do not report the other retrieved molecular abundances in the main catalog table, because they are generally not robustly constrained by the available photometry. More detailed retrieval results, including disk/excess constraints or additional molecular parameters where relevant, are presented in the companion papers focused on individual sources.

\subsection{Evolutionary-Model-Based Mass, Temperature \& Radius}

We convert the retrieved photospheric bolometric luminosities to physical properties using young evolutionary models. This step uses only the retrieved photospheric luminosity and an assumed age. We do not use the retrieval-derived mass, radius, effective temperature, or surface gravity as adopted source properties.

For planetary-mass and low-mass brown-dwarf sources, we use the Sonora/Bobcat evolutionary tracks \citep{marley2018,2021ApJ...920...85M}. For more luminous sources that fall above the Sonora/Bobcat grid (which is near the planetary-mass to brown dwarf boundary at ONC ages), we use the BHAC15 evolutionary models \citep{Baraffe2015}. Masses are reported in $M_{\rm Jup}$ using $1\,M_\odot=1047.3486\,M_{\rm Jup}$, and radii are reported in $R_{\rm Jup}$ using $1\,R_{\rm Jup}=0.10276\,R_\odot$. We note that we use the cloud-free evolutionary models (e.g., Sonora/Bobcat) rather than the cloudy/hybrid models \citep[such as Sonora/Diamondback; ][]{2024ApJ...975...59M}, because the latter begin at 2\,Myr. As a cross-check, at 2\,Myr we compared the masses inferred from both the Bobcat and Diamondback grids and found that the cloudy Diamondback models generally yield masses lower by $\sim$0.5--$1\,M_{\rm Jup}$, but this is generally much smaller than our quoted mass uncertainties. We therefore expect the choice between these grids to have a negligible effect on our inferred masses over the temperature range considered here, though clouds can have much larger effects in other regimes \citep{2024ApJ...975...59M,2025ApJ...986L..26B}. We also note that the newer Sonora Red Diamondback models extend to 1\,Myr \citep{2025ApJ...994..198D}, but were not available when we began this analysis.

\begin{figure*}[]
\centering
\includegraphics[width=0.9\textwidth]{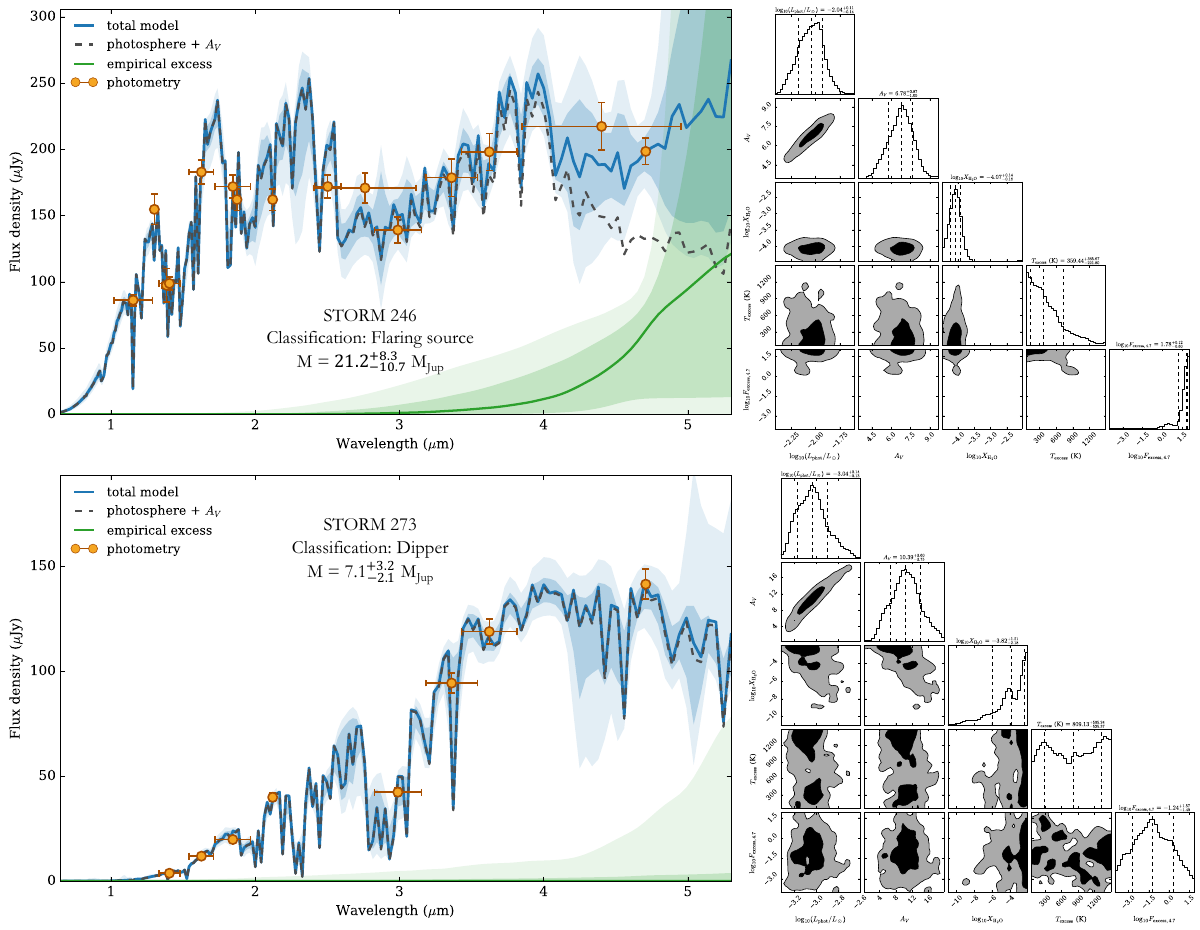}
\caption{Example SED fits for two objects in our sample, STORMs 246 and 273.}
\label{fig:SEDexamples}
\end{figure*}

We evaluate each source at ages of 0.5, 1, and 2 Myr. We cutoff here because this program is focused on the core of the ONC near the Trapezium cluster which is estimated to have a younger age (closer to 1\,Myr) than the outer edges (1--3\,Myr; see discussion in section \ref{sec:oncSTuff}). The 1 and 2 Myr grids are taken directly from the model tables. Because the Sonora/Bobcat grid does not provide a 0.5\,Myr model grid set, we construct one by extrapolating  Sonora/Bobcat sequence to 0.5 Myr using the 1, 2, and 3 Myr model grid ages. Specifically, for each mass point common to those three ages, we extrapolate $\log_{10}(L/L_\odot)$ and $T_{\rm eff}$ as functions of $\log_{10}({\rm age})$ to 0.5 Myr. We then recompute the radius from the Stefan--Boltzmann relation and compute $\log g$ from $GM/R^2$. This extrapolated 0.5 Myr grid is used only to bracket the young end of the plausible ONC age range. We note that the BHAC15 evolutionary models do extend to 0.5\,Myr and are in good agreement with the Sonora/Bobcat extrapolation to this age where the models overlap. { Specifically, at M = 0.010\,M$_{\odot}$, our extrapolated 0.5\,Myr Sonora grid gives a luminosity 9\% higher than the BHAC15 grid, which is comparable to the difference (7\%) between the two models at 1\,Myr and the same mass.}

After this extrapolation, we have grids extending across the full host-mass range probed with this study and to ages down to 0.5\,Myr. Next, at each age, we construct a one-dimensional hybrid isochrone as a function of $\log_{10}(L/L_\odot)$ to stitch together the two model grids. The Sonora/Bobcat grid is used over the luminosity range where it is available. For luminosities brighter than the upper end of the Sonora/Bobcat grid, we append the BHAC15 sequence above the maximum Sonora/Bobcat mass and interpolate within the combined Sonora/BHAC15 grid. We perform the interpolation in luminosity space, because luminosity is the quantity constrained by the retrieval. For a given branch, age, and luminosity percentile, we linearly interpolate the model mass, $T_{\rm eff}$, radius, and $\log g$ as functions of $\log_{10}(L/L_\odot)$.

For each source and retrieval branch, we map the branch-level luminosity posterior onto the evolutionary grids at 0.5, 1, and 2 Myr. We summarize the evolutionary quantities in Table~\ref{tab:oncRetrievalResults} using the median luminosity result from each valid branch-age combination. This typically gives nine values per source: three retrieval branches evaluated at three ages. The adopted value is the median of those valid branch-age values. The lower and upper bounds are set by the second-lowest and second-highest values, respectively. The uncertainties thus reflect the combined range from the retrieval branches and assumed age range, while reducing sensitivity to a single extreme branch-age combination.

The uncertainties should be viewed as the envelope spanning the range of the models rather than formal statistical $1\sigma$ errors. The errors may not capture all possible systematic uncertainties in the evolutionary models themselves, but they do propagate the likely dominant uncertainties, including the treatment of extinction, possible IR excess, and the adopted 0.5--2 Myr ONC age range. As illustrated by the YSES-1b validation test in Appendix~\ref{groundTruthing}, this approach appears to recover the range of values reported for young sources with more complex SEDs (e.g., SEDs with excess and extinction).

We keep the no extinction branch when computing the adopted luminosity for each source for several reasons. First, extinction varies substantially across the ONC, and many sources in our field of view are consistent with very low $A_V$ (making a no extinction solution physically reasonable for a subset of the sample). Second, the no extinction branch retrieval is, in some cases, preferred by the data \citep[e.g.,][]{Reza}. Third, our goal is not to select one single atmospheric parameterization setup as the ``correct'' model, but rather to determine how various choices in how we treat the extinction and IR excess propagate into the source's inferred photospheric bolometric luminosity and therefore evolutionary model properties. This is particularly important because the number of free parameters in the retrievals can be comparable to (or greater than) the number of photometric measurements for some sources. If only a single preferred retrieval branch is adopted it could produce uncertainties that are substantially narrower than we consider justified.

By incorporating all three branches, our reported uncertainties capture this model dependence, as demonstrated by the benchmarking tests in Appendix~\ref{groundTruthing}. Moreover, an individual branch that produces a substantially discrepant source luminosity has little influence on the adopted central value because we take the median over the valid branch/age combinations rather than adopting results from any single retrieval branch.

\begin{figure}[]
\centering
\includegraphics[width=0.46\textwidth]{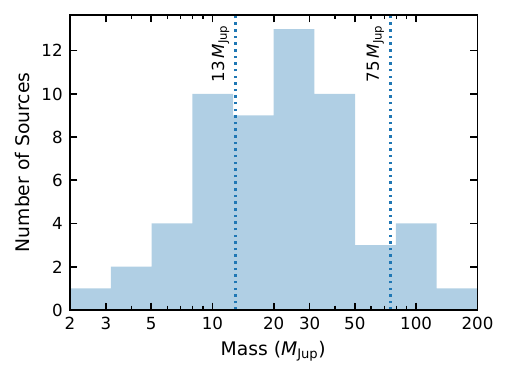}
\caption{Mass distribution of the 57 out of 252 unsaturated sources in our sample for which we compute physical parameters. Masses were computed for (1) sources with dual-band observations, (2) sources with dipper, flare, or transit candidates, and (3) a few additional objects of interest. This is therefore an incomplete (and potentially biased) subsample of the survey rather than a mass-complete sample. In the absence of extinction, sources begin to saturate at masses of $\sim$20--30\,$M_{\rm Jup}$, which explains the decline in the distribution beyond this range. The unsaturated sources at higher masses generally have substantial extinction.}
\label{massDist}
\end{figure}

Examples of two best-fit models for STORMs 246 \citep[a candidate flaring source, see ][]{Maggie} and 273 \citep[a dipper candidate, see][]{Matson} are shown in Figure \ref{fig:SEDexamples}. The SED fits of several additional sources from this set of retrievals are shown throughout the paper series. For the 57 (of our total 252) unsaturated sources for which we compute physical parameters, the resulting mass distribution is shown in Figure~\ref{massDist}.

\subsection{Atmospheric and Membership Diagnostics}

Although our primary use of the retrievals is to estimate bolometric luminosity, the fits also provide useful qualitative diagnostics. In particular, several of the available bands lie on and off broad NIR H$_2$O absorption features. A preference for water absorption at physically plausible abundance values can therefore support the interpretation that a source is a young, cool substellar object rather than a highly extinct background contaminant. We include the retrieved limits on water abundance within the source catalog. We generally find that other retrieved molecular abundances are not reliable. We also note there are many cases where water is not detected, but we suspect the source is a member based on multiple other positive indicators discussed in the next section.

\section{Establishing Membership}\label{members}

\subsection{Source Density Constraints on ONC Membership}

\begin{figure}[]
\centering
\includegraphics[width=0.48\textwidth]{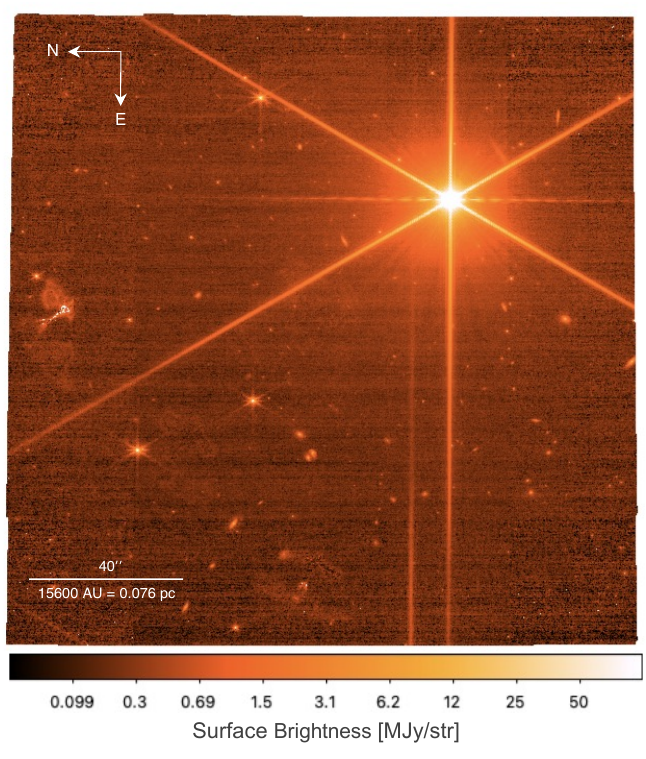}
\caption{To enable PSF subtraction of the brightest stars in our field of view, we obtained imaging of three reference stars. Shown here is one such reference, $\upsilon$~Orionis (HD~36512), observed in the F250M band. This image was also used to estimate the number of background sources expected in our field of view (see text). Note the different color scale and non-linear stretch relative to Figure~\ref{Footprint}.}
\label{RefStar}
\end{figure}

We assess the fraction of our sources that are likely ONC members and define the metrics used as indicators of membership throughout our survey. We first note that our observations target a highly crowded region of the ONC, with stellar densities in the central cluster reaching $\sim10^4$\,stars\,pc$^{-3}$ \citep{1998ApJ...492..540H}. To estimate the level of field contamination, we compare the number of sources detected in our field to that in a reference star image in a comparatively sparse field { located about 2$^\circ$ from the Trapezium core, well beyond even the GO~1256 field of view} ($\upsilon$~Orionis; Obs.\ ID \texttt{jw08155-o004\_t003\_nircam\_clear-f250m}; see Figure~\ref{RefStar}).

There are 44 sources in the reference field with peak-pixel surface brightnesses exceeding 10~MJy~sr$^{-1}$, comparable to the detection threshold of our faintest sources. We note that although sparse in comparison to our pointing, this reference field is not a truly random patch of sky: $\upsilon$~Orionis is part of the Orion~OB1c association, and some sources in this field are therefore likely associated with Orion~OB1c rather than being background objects. Thus, this count likely overestimates the true background source density. It likely also overestimates the number of contaminants detectable in our science field, because extinction toward the ONC core is significantly higher \citep[$A_V\approx30$;][]{scandariatoExtinctionMapOmc1_2011} than in the reference field. Nevertheless, we proceed conservatively by treating all sources other than the reference star itself as background, effectively assuming this field is representative of a random pointing.

The reference field covers a larger area because of dithering ($163'' \times 163''$, compared with $128'' \times 128''$ for the F250M long-wavelength field), corresponding to an expected $\sim$27 background sources within our science field of view. In comparison, we report 252 unsaturated light curves here and briefly discuss an additional 231 saturated sources. The true number of unsaturated sources is likely closer to $\sim$250-300, although some are obscured or strongly contaminated by stellar diffraction spikes and are not recovered in this work. However, some fraction of the unsaturated sources we flagged, especially in the dusty quadrant, are more likely dust clumps than true sources, although these things can be difficult to distinguish as the spatial scale of the dust structure is similar to the source PSF size. We estimated that the science field contains about 500--600 detected sources in total, only a subset of which are analyzed in this paper series. Adopting the lower end of this range conservatively, at most $\sim$27/500, or $\sim$5\%, of the detected sources are expected to be background (or foreground) contaminants.

This estimate of non-member background sources is conservative. Most sources in the reference field lie near the adopted detection threshold of 10~MJy~sr$^{-1}$ and would only be detectable in the absence of significant extinction. Given the substantial dust and extinction toward our ONC pointing, faint background sources behind the clusters nebulosity are unlikely to contribute significantly to contamination. In practice, only the brightest sources (e.g., $\gtrsim$100~MJy~sr$^{-1}$) are likely to be detectable through the dense nebulosity. These comprise $\sim$15\% of the sources in the reference field (7 of 44), corresponding to only $\sim$4 sources in our science field, or $\sim$1\% of all detected sources.

Therefore, given the high source density in this region, we expect the vast majority of detected sources to be ONC members. Based on this comparison alone, prior to applying additional membership diagnostics, we estimate that only $\sim$1--5\% of sources in our field are non-members. We intentionally targeted the densest region within the densest nearby young cluster to maximize the number of light curves in our sample. Although we expect only a few (if any) foreground/background contaminants among the hundreds of extracted light curves, the sample does include flat light curves. As discussed previously, these flat light curves likely arise either from ``knots'' of nebulosity that are not genuine sources (but has similar spatial scales) or from very faint or highly extincted sources whose light curves lack the precision needed to detect variability. We treat detectable variability as evidence that an ambiguous candidate source is a genuine source rather than a dust clump.

\subsection{Classic Membership Metrics Employed}


We do not have spectroscopic observations for the sources in our sample (although a small subset has been or will be observed as part of GO~\#7782; \citealt{2025jwst.prop.7782L}, with those data remaining proprietary until 2027). In the absence of spectroscopy, we instead rely on a combination of youth indicators to assess probable cluster membership. The application of these diagnostics is described in detail in companion survey papers focused on individual sources or subsets of the sample. For some sources, our SED fits also provide a confident detection of IR excess (consistent with circumstellar or circum-substellar material). IR excess from dusty disks is a well established indicator of youth and has been used to identify young stellar objects throughout Orion \citep{2012AJ....144..192M}. We treat statistically significant IR excess detections from our SED retrievals as additional supporting evidence for ONC membership for a few well studied cases within the series.

\subsection{Light Curve Membership Metrics Employed}

In addition to the diagnostics described above, we leverage information contained within the light curves themselves as a complementary indicator of cluster membership. Variability on its own is not a definitive membership metric, but it can provide valuable supporting evidence.

A large fraction of our sources ($>$50\%) exhibit variability, with many showing periodic or quasi-periodic behavior on timescales of one to hundreds of hours. Such variability is commonly observed among young ($\sim$1~Myr) low-mass stars and brown dwarfs in the ONC, where rotation periods of $\sim$1--5 days are typical \citep{2009A&A...502..883R}. In contrast, the dominant contaminant populations are less likely to exhibit variability on these timescales. For example, background red giants typically show variability on much longer timescales ($\sim$30--300 days), while galaxies do not exhibit coherent periodic variability. Field M dwarfs can exhibit a range of rotation periods, including rapid rotation, but only a small fraction have few-day periodic variability \citep{2022ApJ...936..109P}.

Given our estimated contamination fraction of only $\sim$1--5\%, the prior probability that any given source is an ONC member is already high ($\sim$95--99\%). In this regime, the presence of variability on timescales consistent with young, low-mass objects provides additional discriminatory power. While no single variability metric is sufficient to confirm membership, the detection of such variability can substantially increase the posterior probability of membership.

We also identify transit-like events in a subset of light curves. While the presence of a transit is not itself a definitive indicator of cluster membership, transits are expected to be more readily detectable in young populations. Young stars and substellar objects have larger radii than their older field counterparts \citep{2006Natur.440..311S,2015A&A...577A..42B,2021ApJ...920...85M}., increasing the geometric transit probability by about an order of magnitude. As a result, detections of transits are more likely in a young cluster than among older field stars contaminating our field, and can also arguably provide additional supporting evidence for membership when present.

In addition to rotation periods and transit-like events, dipper and flare behavior provide arguably even stronger evidence of youth. Dipper-like variability is associated with occultations by circumstellar or circum-substellar material, while flares indicate magnetic activity characteristic of young, low-mass objects. We therefore treat convincing dipper or flare signatures as strong evidence that a source is an ONC member. Overall, light curve behavior serves as an important complementary membership diagnostic. When combined with the high source density and the additional youth indicators described above, it further strengthens the membership classifications adopted in companion manuscripts focused on individual sources or subsets of the sample.

\section{Overview of GO 8155 Science Results}
\label{scienceResults}

The preceding sections of this paper establish the observational, photometric, and source characterization framework for the GO~8155 survey. Here, we summarize the key scientific results from the survey, which are presented in greater detail in this paper series. At an age of only $\sim1$\,Myr, atmospheric modulation, magnetic activity, accretion, and occultations by circum-substellar material can all contribute to the features in our light curves, and several sources exhibit complex combinations of these behaviors. This overlap and complexity, not seen in more mature field-age populations, is itself an important result of our study.

\subsection{Variability and Rotation}

The dedicated variability analysis classifies more than half (26/36) of the unsaturated, dual-band light curve sample as variable \citep{Allie}. Among the variable sources with reliable period constraints, about half (11/21) of those are consistent with rotational modulation and an additional 4 are smooth, but high amplitude. The remaining variable light curves exhibit light curve structures that may be caused by material surrounding the source rather than in its atmosphere. The morphologies in this case tend to include high-amplitude, rapidly evolving, or complex behavior rather than more stable rotational modulation.

The GO~8155 observations therefore extend uniform, high-precision variability measurements across a uniform-age ($\sim1$\,Myr) population spanning planetary-mass objects, brown dwarfs, and low-mass stars, although the majority of our unsaturated source are in the low-mass substellar regime. The subset of simultaneous F162M and F250M light curves further probe the wavelength dependent variability of these substellar worlds. However, we find that many inferred periods are comparable to or longer than the $\sim65$\,hr total observing baseline, and future longer baseline observations are required to confidently establish rotational periods for a large fraction of our sample. A complete description of the variability, rotation periods, and a discussion of light curve morphologies is presented in \citet{Allie}.

\subsection{Flares and Magnetic Activity into the Planetary-mass Regime}

GO~8155 also produced the first near-infrared catalog of flaring substellar worlds in the ONC. Thirteen flare-like events were identified on 11 of our 252 unsaturated sources over the short 36\,hr of total observation time \citep{Maggie}. This fraction is a lower limit because the observations cover a relatively short baseline, and some of the 252 unsaturated sources are likely dust clumps. The inferred host masses span approximately $9-82\,M_{\rm Jup}$. The lowest-mass flaring source, STORM~80, has an estimated mass of $9.3^{+3.8}_{-2.7}\,M_{\rm Jup}$, and so this detection is likely to be the first flare reported from a planetary-mass world.

The inferred in-band flare energies span approximately $10^{30}-10^{32}$\,erg. If that emission is produced by magnetic reconnection within the photosphere, the flare energies imply minimum magnetic field strengths of up to about 0.2\,kG \citep{Maggie}. Together, these results give us the first detection of flares on planetary-mass worlds and provide rare constraints on magnetic activity, demonstrating that it persists into the planetary-mass regime. 

\subsection{Dipper Planets and Circum-substellar Material}

The survey identifies about 25 potential dippers among the 252 unsaturated light curves \citep{Matson}. Fifteen exhibit a complex, more structured morphology, characteristic of what is expected for classical young stellar dippers (although these are much lower mass) while the remaining 10 show comparatively smooth, but very high-amplitude changes in brightness. Peak-to-trough amplitudes range from around $4\%$ to $45\%$. The inferred masses extend to sources that are only $\sim7\,M_{\rm Jup}$, establishing a sample of dippers well into the planetary-mass regime.

The dual-band light curves provide direct evidence that circum-substellar dust contributes to at least some of the observed dipper behavior. Several of our dippers show $\sim$linear color-magnitude trends consistent with dust extinction. Notably, STORM~64 and STORM~66 exhibit reddening slopes shallower than expected for typical interstellar grains, suggesting occultations by larger, locally processed grains within the circum-substellar disk \citep{Matson}. Some of the smooth, high-amplitude light curves may instead be produced partly by rotational modulation, while several complex dippers contain short-duration substructure that can resemble flares or transits — the line between these morphologies tends to be blurred and it is hard to draw sharp lines between the categories. Longer and more continuous monitoring, ideally in more spectral bands, would be required to distinguish periodic from random behavior, and determine whether the lowest-mass candidates are occulted by circum-substellar disks or other structures.

\subsection{Candidate Transiting Companions}

Separate from STORM~58, the survey-wide transit search identified single-transit candidate events associated with { several} host light curves spanning a host mass range of planetary-mass to stellar \citep{Brooke}. 
The inferred candidate radii from the F250M light curves span a range of { $4-8\,R_\oplus$ and are detected at $>$5$\sigma$}. 
However, these statistical significances quantify the presence of the dimming events, but do not establish that those events are transits. Because each of these candidate transit events is observed only once, it is not known if the events are periodic, and several hosts also display dipper-like, flare-like, or other complex variability.

\begin{figure*}
\centering
\includegraphics[width=0.9\textwidth]{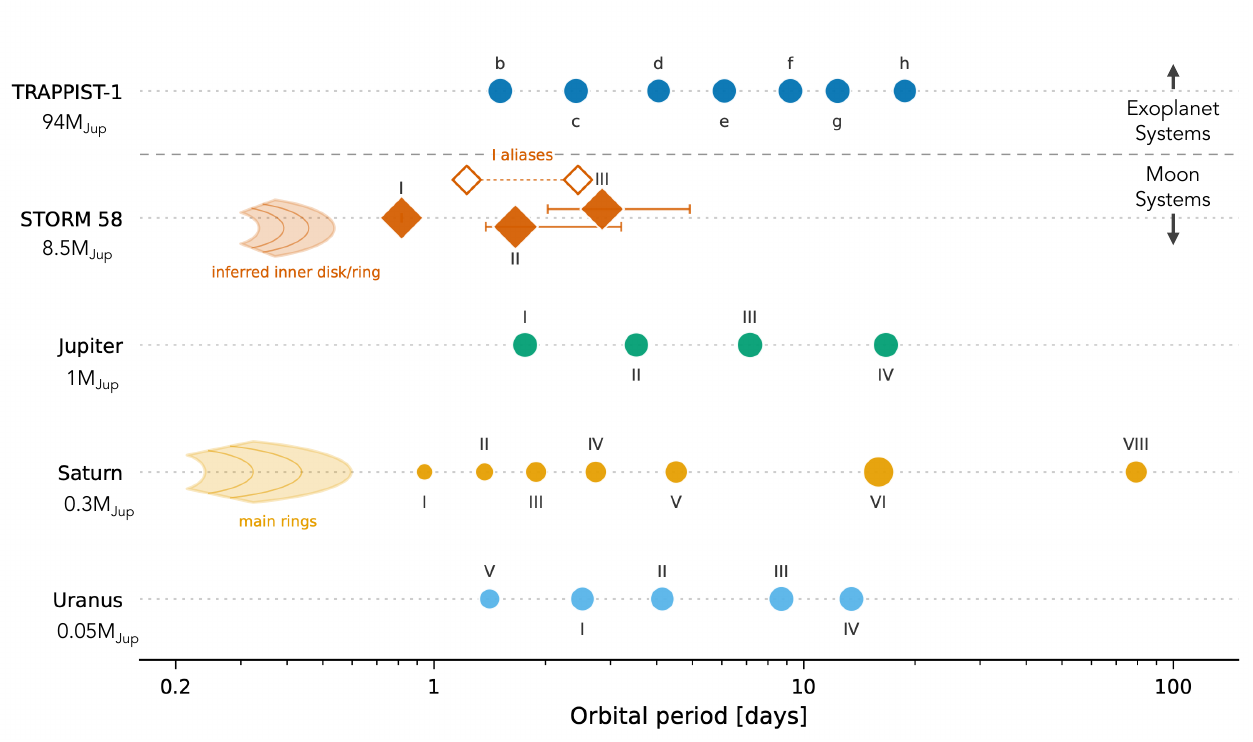}
\caption{The measure orbital periods of the STORM~58 exomoon and exoring candidates compared with the TRAPPIST-1 planets and the moon systems of Jupiter, Saturn, and Uranus. For STORM~58 moon~i, the filled diamond marks the most highly favored $0.8$ day period, while the open diamonds mark the two additional allowed aliases at $1.2$ and $2.4$ days. The compact spacing of the STORM~58 candidates resembles the architectures of the Solar System giant planet moons and the TRAPPIST-1 resonant chain.}
\label{TheMoonSystem}
\end{figure*}

The exceptionally young ages of these systems also make their inferred radii difficult to interpret. The mass-radius relation is calibrated for mature exoplanets and Solar System bodies, but that is not applicable at ages of only $\sim0.5$--$2$\,Myr. Newly formed terrestrial- and sub-Neptune-mass objects have an optically thick primordial H/He envelopes \citep{Hayashi1979,Tang2026,Andrew} and have radii many times ($\sim10\times$) larger than ``main sequence” radii. Evolutionary calculations suggest that approximate secondary companion masses of $\sim0.2$ to $\sim20\,M_\oplus$ for the observed radius range \citep{Brooke}. If confirmed, these candidates would include the youngest known transiting companions and the first transiting companions discovered around brown-dwarfs. They could also provide a direct observational window into early-earth analogs and evolution (constraining our initial conditions for understanding the evolution of life here on earth), primordial envelopes of proto-terrestrial worlds, initial entropies for planet and moon formation models, atmospheric loss at early ages, and volatile inventories that shape the subsequent evolution of rocky and sub-Neptune-sized worlds \citep{2007ApJ...655..541M,2012ApJ...745..174S,2014MNRAS.437.1378M}.

Young star-forming regions are ideal for these transit searches. The substellar members of these young clusters remain self-luminous from formation so that the light from substellar hosts can be monitored directly. The inflated radii of these substellar worlds also increase the transit probability. Confirming even a subset of the candidates identified in GO~8155 would begin to bridge the currently unexplored companion population between the moons of our Solar System gas giants and ultracool stars, such as TRAPPIST-1. More specifically, a confirmed population of transiting substellar companions would establish that monitoring young clusters is a viable route toward measuring a population of these worlds, obtaining occurrence rates and understanding the architecture of planets and moons around the lowest-mass stellar, substellar and planetary-mass hosts.

\subsection{STORM~58}\label{sec:storm58}

STORM~58 is by far the most striking individual source identified by GO~8155. Before the formal statistical transit search was conducted, the source stood out during the visual inspection of the survey because of multiple prominent, short-duration dimming events that were immediately apparent by eye in this otherwise comparatively low-amplitude variable light curve. Subsequent higher-precision reductions revealed four candidate transit events, making STORM~58 unique within the survey in exhibiting multiple discrete, high-S/N events around the same planetary-mass host \citep{Reza}.

The dedicated discovery analysis demonstrates that the events are recovered using several independent aperture- and PSF-based light curve reduction methods, that the signal is not reproduced by the local background or neighboring sources, and that the transit detections are statistically supported by multiple analyses \citep{Reza}. STORM~58 has an inferred mass of approximately $8.5\,M_{\rm Jup}$, and independent long-baseline astrometry coupled with other metrics establishes it as a bona fide member of the ONC \citep{Kyle}. Two of the four events have consistent morphologies and our favored interpretation is that these two events are repeated transits of the same exomoon. Although more observations are needed to confirm, our favored interpretation implies the system hosts three candidate transiting exomoons on $\sim$1-5\,day orbits, with the smallest candidate observed twice \citep{Andrew}. The orbital period posteriors allow for period combinations consistent with a possible Laplace-like resonance (analogous to that of Io, Europa, and Ganymede) although the periods are currently too poorly constrained to establish such a configuration. The candidate masses are strongly age-dependent, but we find that the minimum allowed masses (assuming a $0.1$\,Myr moon cooling age and the 16th percentile model) are sub-Earth for all three candidates (0.62\,M$_\oplus$, 0.75\,M$_\oplus$ and 0.64\,M$_\oplus$, respectively), whereas older ages favor substantially more massive moons \citep{Andrew}. Further, we find that all three transits are diluted, and we attribute this to warm ($\sim1000$\,K) IR excess supported by the SED fit that implies the presence of an inner disk or exoring at the Roche limit \citep{Andrew}.

As illustrated in Figure~\ref{TheMoonSystem}, the inferred periods place the candidate STORM~58 system in a compact architectural regime broadly comparable to those of the moon systems of the Solar System giant planets. If confirmed, such a system would provide the first direct empirical constraints on satellite formation and evolution beyond the Solar System, and suggest that Solar System moon-like architectures may be commonplace. The detection method is likely also scalable: monitoring the light of self-luminous planetary-mass objects in young clusters could ultimately enable population-level measurements of exomoon occurrence and architecture with JWST and Roman.

The environment of STORM~58 provides an additional connection between satellite formation and the clustered environments in which many systems originate. The source lies at a projected separation of approximately 3860\,AU from the massive $\theta^1$~Ori\,C system. Our evolution calculations indicate that a combination of bolometric irradiation from the young host planet and external EUV photoevaporation from $\theta^1$~Ori\,C can strip primordial H/He atmospheres from $\sim$earth-mass moons, while a future $\theta^1$~Ori\,C supernova would add a brief enhancement in atmospheric escape \citep{James}. STORM~58 may therefore offer not only a view of exomoon architectures at a young age of 1\,Myr, but also an opportunity for studying how the environment of a massive star-forming region shapes the earliest atmospheric evolution of both planets and moons.

\section{Conclusion}

This paper establishes the observations and methods that are foundational for the GO~8155 paper series. We describe our JWST/NIRCam observing strategy, the primary light curve extraction and systematics correction for the full sample, calibrated photometric extraction techniques, how we conduct light curve classification, source membership assessment, and the framework used to estimate the physical properties, including mass, of the young, primarily substellar objects in the survey. From the $\sim$500 monitored saturated and unsaturated sources, we construct 252 unsaturated light curves comprising primarily substellar mass worlds. The light curves achieve a median point-to-point scatter of $\sim$4.5\,ppt at the exposure time of 54\,s (64~s cadence due to 10~s readout) and a median scatter of $\sim$1.3\,ppt after binning to a 1-hour cadence. The sample includes about 40 light curves of sources with inferred masses below $13\,M_{\rm Jup}$, such that the GO~8155 program results present more planetary-mass light curves than all prior literature combined and more than double the published census.

The survey reveals a remarkable diversity of light curve morphologies, extending previously undetected physical phenomena, such as flares and dippers, into the planetary-mass regime. The papers within this series find widespread variability and rotational modulation \citep{Allie}, near-infrared substellar flares \citep{Maggie}, a substantial population of substellar and planetary-mass dipper candidates \citep{Matson}, and candidate transiting companions around some of the youngest and lowest-mass hosts \citep{Brooke}. Multiple light curve morphologies frequently occur in the light curve of a single source, demonstrating that atmospheric variability, magnetic activity, accretion, circum-substellar dust, and short-duration occultations must all be considered together when interpreting the light curves of these extremely young substellar (including planetary-mass) worlds. Most notably, STORM~58 exhibits multiple robust transit-like events whose favored interpretation is a compact candidate multi-moon system with an inner disk/exoring \citep{Reza,Andrew,Kyle}. We conclude that JWST is capable of revealing time-domain physics in planetary-mass objects via high-precision monitoring of young clusters which probes the atmospheric, magnetic, disk, and companion properties of these worlds all within a single, coeval environment.

The source catalog, sky positions, and all unsaturated-source light curves constructed for this work are available through the GO~8155 Zenodo repository at \dataset[doi.org/10.5281/zenodo.24443008]{https://doi.org/10.5281/zenodo.24443008}. Reduction of the saturated-source sample is ongoing and will be reported in subsequent work. Preliminary recovery of a saturated eclipsing binary with a point-to-point scatter of approximately 1.2\,ppt demonstrates that the dataset contains substantial additional time-domain information. GO~8155 establishes young stellar clusters as powerful laboratories for studying the formation and early evolution of substellar worlds and their companions, while providing an empirical foundation for longer and wider monitoring campaigns with JWST and the forthcoming Roman Space Telescope.

\begin{contribution}
M.A.L. conceived and designed the GO~8155 observing program, wrote and led the JWST proposal, led execution and analysis of the program, and performed the primary analysis and writing for this manuscript, except where otherwise noted. A.V. constructed the light curve pipeline, built the light curves, and wrote Section~\ref{LCs}. M.D.F. performed the GTO~1256 photometry and wrote Section~\ref{Phot1256}. J.M.V. served as co-PI on the GO~8155 proposal and provided expertise on the substellar variability science case. B.K. made Figure~\ref{morphs}. M.A.L., A.V., M.S.-F., B.K., M.G., M.J., A.M.M. and M.J.W. conducted the light curve morphology classification. The remaining authors provided comments and edits on this manuscript and led or contributed substantially to the analysis and reporting of results in companion papers from this survey.

The idea for this survey was developed over many years preceding this work: M.A.L. conceived the original observational approach of searching for transiting exomoons around self-luminous free-floating planetary-mass objects and developed and first implemented this methodology in work preceding GO~8155. M.S.-F. subsequently identified a Roman WFI RFI as an opportunity to extend this science case, and A.V. conceived the idea of scaling the approach to population-level searches in young star-forming regions, including the ONC. M.A.L. led the calculations establishing the feasibility and sensitivity of such a population-scale survey, which contributed to the development of the TEMPO concept, while M.S.-F. led the Roman RFI response. M.A.L. later applied the idea to JWST/NIRCam implementation of the young-cluster monitoring strategy that became GO~8155, structuring the proposal around substellar variability as its primary science case while retaining searches for transiting companions as an ancillary science case. 
\end{contribution}

\begin{acknowledgments}
We thank Achrene Dyrek, the STScI technical expert and NIRCam reviewer for GO~8155, for her support in preparing the observations, which was critical to the program’s success. { We thank the anonymous referee for their constructive comments, which improved the manuscript and the physical parameter estimation framework.} We thank Michiel Darcis for sharing the YSES-1b data used in our validation analysis. We have benefited from many helpful discussions about this work and thank all those who shared their thoughts and insights along the way. LLMs (GPT-5.6 Sol; OpenAI) were used to assist with duplicating, troubleshooting, refining, and parallelizing existing code, tabulating results and making proof revisions (e.g., copy-editing) after the scientific text had been drafted by the authors. The authors take responsibility for the entirety of the text.

AMM acknowledges the support of the European Research Council (ERC) Starting Grant (ExoPEA: 01164652). This material is based upon work where B.K. was supported by the National Science Foundation Graduate Research Fellowship Program under Grant No.~DGE 2241144. Any opinions, findings, and conclusions or recommendations expressed in this material are those of the author and do not necessarily reflect the views of the National Science Foundation. M.D.F. is supported by an NSF Astronomy and Astrophysics Postdoctoral Fellowship under award AST2303911.

This work is based on observations made with the NASA/ESA/CSA James Webb Space Telescope. The data presented in this paper were obtained from the Mikulski Archive for Space Telescopes (MAST) at the Space Telescope Science Institute. The specific GO~8155 observations analyzed can be accessed via \dataset[https://doi.org/10.17909/96w0-ds39]{https://doi.org/10.17909/96w0-ds39}. GTO~1256 JWST/NIRCam archival imaging of the ONC was used for supplemental photometry and can be accessed via \dataset[https://doi.org/10.17909/qb1v-fc62]{https://doi.org/10.17909/qb1v-fc62}.  STScI is operated by the Association of Universities for Research in Astronomy, Inc., under NASA contract NAS5–26555. Support to MAST for these data is provided by the NASA Office of Space Science via grant NAG5–7584 and by other grants and contracts. These observations are associated with program GO\,\#8155. Support for program GO\,\#8155 was provided by NASA through a grant from the Space Telescope Science Institute, which is operated by the Association of Universities for Research in Astronomy, Inc., under NASA contract NAS 5-03127.

This research has made use of the VizieR catalogue access tool, CDS, Strasbourg, France (DOI: \url{10.26093/cds/vizier}). This research has made use of the SIMBAD database, operated at CDS, Strasbourg, France. This research has made use of the NASA Astrophysics Data System.
\end{acknowledgments}

\section*{Data Availability} The source catalog, sky positions, and unsaturated light curves
produced by this survey are available on Zenodo at \dataset[doi.org/10.5281/zenodo.24443008]{https://doi.org/10.5281/zenodo.24443008}.

\facilities{\it JWST}.

\software{{\tt astro.py} \citep{2013A&A...558A..33A, 2018AJ....156..123A, 2022ApJ...935..167A}, {\tt numpy.py} \citep{2020NumPy-Array} {\tt dust\_extinction} \citep{2024JOSS....9.7023G}, {\tt MULTINEST} \citep{2009MNRAS.398.1601F,2014A&A...564A.125B} {\tt POSEIDON} \citep{MacDonald2017,MacDonald2023}, {\tt SAOImage DS9} \citep{2000ascl.soft03002S}, {\tt corner.py} \citep{2016JOSS....1...24F}, {\tt dynesty} \citep{2020MNRAS.493.3132S}, {\tt Matplotlib} \citep{2007CSE.....9...90H}, {\tt pandas} \citep{2020zndo...3715232R}, {\tt SciPy} \citep{2020NaMet..17..261V}, {\tt GNU Parallel} \citep{2015zndo.....16303T},
{\tt IPython} \citep{2007CSE.....9c..21P},
{\tt Jupyter} \citep{2016ppap.book...87K}, {\tt astroquery} \citep{2019AJ....157...98G}, {\tt Photutils} \citep{2025zndo..17129028B}
}

\vspace{4mm}
\appendix
\vspace{-7mm}
\section{Ground-truthing the Mass-estimation Technique}\label{groundTruthing}

The interpretation of the discovery space explored in this paper series depends critically on the accuracy of the source mass estimates. We therefore assess whether our mass-estimation framework produces reasonable and reliable results for young substellar objects. As a validation test, we apply the same framework used for the ONC sources to two well-studied benchmark companions, $\beta$~Pic\,b and YSES-1b.

For these still young, but slightly older than the ONC benchmark systems, we applied the same retrieval and evolutionary-model framework used for the ONC sources, but adjusted the surface-gravity prior to $\log g_{\rm cgs} \sim \mathcal{U}(3.5,4.6)$. For $\beta$~Pic\,b \citep{2009A&A...493L..21L}, we used the six available NIRCam photometric measurements \citep{2024AJ....168...51K}. This is toward the lower end of, but still within, the range of photometric points typically available for our ONC fits, and therefore provides a useful test of our method in a relatively data-limited case with similar SED coverage.
A dynamical mass of $11.90^{+2.93}_{-3.04}\,M_{\rm Jup}$ has been measured for $\beta$~Pic\,b \citep{2021A&A...654L...2L}. Applying our framework at an age of $23\pm3$~Myr, we infer a mass of $12.7^{+1.3}_{-0.8}\,M_{\rm Jup}$. Although our central estimate lies slightly toward the high end of the dynamical constraint, the two measurements are consistent within $1\sigma$.

However, $\beta$~Pic\,b does not have substantial extinction or a known circumplanetary disk, both of which impact the photometry of many sources within the ONC. It therefore gives a clear validation of the underlying luminosity-to-mass framework used in this work, but does not fully test our method under a more complicated environmental conditions present in the ONC, where extinction and IR excess can make accurate mass estimates notably more difficult. We therefore also test our method using YSES-1b.

YSES-1b is a low-mass companion orbiting a young (12--30\,Myr) solar-mass star at a separation of 146$^{+16}_{-10}$\,AU \citep{2025AJ....170..273R}. This object provides a useful test case because, similar to $\beta$\,Pic\,b, it lies in a mass range similar to that of many of our targets and is young, although not as young as the ONC population, however, unlike $\beta$\,Pic\,b, it has a known IR excesss/disk as well as possible dust extinction. Moreover, YSES-1b has been studied in detail by several groups \citep{2020MNRAS.492..431B, 2023AJ....165...85W, 2026arXiv260526805D}, allowing us to compare our results against multiple independent mass estimates (we note that YSES-1b does not have a dynamical mass; these estimates are instead derived from evolutionary models constrained by its observed spectra and/or photometry). These particular studies are also based primarily on photometry rather than spectroscopy, and use a number of imaging bands and photometric measurements comparable to those available for many sources in our sample.

Using the exact same photometry as \cite{2026arXiv260526805D}, we applied the same retrieval and evolutionary-model framework used for the ONC sources, but made the same adjustment to the surface-gravity prior as in the $\beta$~Pic\,b case. We otherwise kept the methodology unchanged and evaluated the inferred mass at the two ages commonly adopted in the literature, $15\pm3$ and $27\pm3$~Myr. The reason for this test is to determine if our photometry based mass-estimation technique recovers values consistent with the ones reported for a well-studied young object.

\begin{figure*}[t]
\centering
\includegraphics[width=0.96\textwidth]{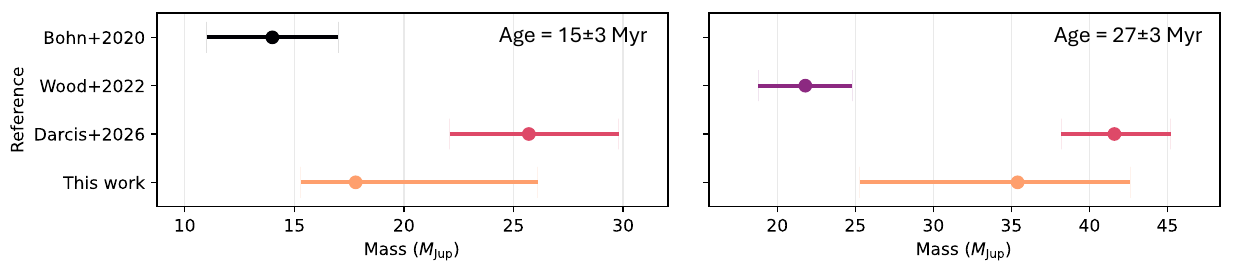}
\caption{Mass estimates for YSES-1b at assumed ages of $15\pm3$~Myr and $27\pm3$~Myr. Our photometry-based estimates are compared with values reported in the literature. Points indicate the adopted values, and horizontal error bars show the uncertainty.}
\label{fig:yses1b_mass_comparison}
\end{figure*}

The resulting mass estimates are listed in Table~\ref{tab:yses1b_mass_comparison} and compared visually in Figure~\ref{fig:yses1b_mass_comparison}. At both assumed ages, our inferred masses are broadly consistent with the literature values. Our estimates fall somewhat closer to the higher-mass determinations, while the broader uncertainty intervals encompass or nearly overlap the full range (1\,$\sigma$ uncertainties) of published measurement. Beyond the literature ground-truthing comparison, we note that these mass estimates assume that the stellar age is an appropriate proxy for the companion's cooling age. However, YSES-1b shows evidence for circumplanetary material and ongoing accretion \citep[e.g.,][]{2025Natur.643..938H,2026arXiv260526805D}, which may make its effective cooling age younger than the age of the stellar system. If its effective cooling age is substantially younger, for example $\lesssim 6$\,Myr, the inferred mass would decrease and could place YSES-1b in the planetary-mass (exoplanet) regime. Regardless, adopting the same stellar ages assumed in the literature allows us to reproduce the published mass estimates, demonstrating that our framework retrieves reasonable and internally consistent masses.

\begin{table}
\centering
\caption{Comparison of YSES-1b mass estimates from the literature and this work.}
\label{tab:yses1b_mass_comparison}
\begin{tabular}{lcc}
\hline
Reference & Mass at 15 Myr & Mass at 27 Myr \\
          & ($M_{\rm Jup}$) & ($M_{\rm Jup}$) \\
\hline
Bohn+2020   & $14.0 \pm 3.0$             & -- \\
Wood+2023   & --                         & $21.8 \pm 3.0$ \\
Darcis+2026 & $25.7^{+4.1}_{-3.6}$       & $41.6^{+3.6}_{-3.4}$ \\
This work             & $17.8^{+8.3}_{-2.5}$       & $35.4^{+7.2}_{-10.1}$ \\
\hline
\end{tabular}
\end{table}

Our uncertainties are wider than those reported in most individual studies because they are designed to capture both the dependence on the retrieval model and the uncertainty in the assumed age. In particular, we combine the results from the different retrieval branches rather than selecting a single preferred atmospheric model. Conversely, when we report a relatively narrow mass range for an ONC source, this generally indicates that the different retrieval branches and assumed ages all produce similar results. Because the primary differences among our retrieval branches are the treatment of extinction and IR excess, this convergence typically indicates that neither has a strong effect on the inferred luminosity. This is consistent with our benchmark results: the inferred mass of $\beta$~Pic\,b has relatively small uncertainties because there is little or no extinction or IR excess, whereas the mass of YSES-1b is substantially less well constrained because the presence of extinction and excess introduces greater uncertainty in its photospheric luminosity. The agreement obtained for both benchmark systems therefore supports the use of this framework for estimating accurate masses of the young sources in our survey.

{
\section{Physical Parameter Dependence on R$_V$}\label{Rv5p5}

The physical parameters reported for our sources in table \ref{tab:oncRetrievalResults} use the \cite{2023ApJ...950...86G} extinction-law parameter, R$_V$ = 3.1, which is a commonly used Milky Way value. However, other work \cite{2021ApJ...908...49F} has shown that R$_V$=5.5 may be a better fit for the ONC, specifically near the Trapezium. In table \ref{tab:oncRetrievalResultsRv55} we report a second set of physical parameters for our sources recomputed with this higher R$_V$ value. We find that this shift does increase the mean bolometric luminosity of our sources by a 0.05 dex or about 12\%, consistent with the findings of \cite{2021ApJ...908...49F}, which saw an increase of about 0.1 dex from changing the R$_V$ in their sample (ours may be slightly lower due to our broader spectral coverage of sources in the region where most of their bolometric luminosity is emitted). However, we find that this negligibly increases the masses computed at R$_V$ = 3.1 (e.g., no retrieved values differ by more than 1$\sigma$). However, we do note that there is some scatter in our results with an median absolute normalized difference of $\sim$0.2$\sigma$ from the mass values in table \ref{tab:oncRetrievalResults}. This scatter could be partly due to the sampling precision of our retrievals, as our settings were chosen to balance the substantial computational cost with the goal of achieving precisions at a level smaller than our quoted uncertainties. Therefore, for sources with lower reported masses in this table, the decrease may reflect run-to-run sampling variability rather than a response to the change in $R_V$. This compilation thus probes not only our sensitivity to $R_V$ (which gives the overall 0.05 dex increase in luminosity) but also the numerical repeatability of the physical parameters inferred for this sample.  

\startlongtable
\begin{deluxetable*}{lcccccc}
\tabletypesize{\footnotesize}
\tablewidth{0pt}
\tablecaption{Physical parameters inferred with $R_V=5.5$ \label{tab:oncRetrievalResultsRv55}}
\tablehead{
\colhead{Source} &
\multicolumn{3}{c}{Retrieved parameters} &
\multicolumn{3}{c}{Evolutionary-model parameters} \\
\colhead{} &
\colhead{$\log_{10}(L_{\rm bol}/L_\odot)$} & \colhead{$A_V$} &
\colhead{$\log_{10}X_{\rm H_2O}$} & \colhead{$R$} &
\colhead{$T_{\rm eff}$} & \colhead{$M$} \\
\colhead{} & \colhead{} & \colhead{(mag)} &
\colhead{} & \colhead{($R_{\rm Jup}$)} & \colhead{(K)} &
\colhead{($M_{\rm Jup}$)}
}
\startdata
STORM~054 & $-2.76^{+0.86}_{-0.86}$ & $10.8^{+7.0}_{-10.8}$ & $-3.0^{+0.9}_{-1.8}$ & $2.46^{+1.52}_{-0.66}$ & $2349^{+293}_{-655}$ & $10.1^{+14.9}_{-6.4}$ \\
STORM~055 & $-1.94^{+0.67}_{-0.61}$ & $3.9^{+3.0}_{-3.9}$ & $-7.9^{+3.6}_{-2.8}$ & $4.69^{+3.13}_{-1.81}$ & $2725^{+171}_{-264}$ & $33.7^{+41.8}_{-20.1}$ \\
STORM~057 & $-1.98^{+0.51}_{-0.53}$ & $4.5^{+1.5}_{-4.5}$ & $-4.7^{+2.0}_{-5.6}$ & $4.53^{+0.60}_{-1.53}$ & $2656^{+114}_{-177}$ & $29.8^{+10.8}_{-15.3}$ \\
STORM~058 & $-3.13^{+0.28}_{-0.12}$ & $2.1^{+2.9}_{-2.1}$ & $-4.0^{+0.4}_{-0.2}$ & $2.08^{+0.08}_{-0.11}$ & $2063^{+58}_{-80}$ & $6.2^{+2.6}_{-1.9}$ \\
STORM~059 & $-2.34^{+0.41}_{-0.83}$ & $6.2^{+2.9}_{-6.2}$ & $-4.3^{+1.5}_{-6.7}$ & $3.24^{+0.28}_{-1.17}$ & $2515^{+108}_{-458}$ & $14.2^{+10.7}_{-8.0}$ \\
STORM~060 & $-2.16^{+0.55}_{-0.06}$ & $0.7^{+4.9}_{-0.7}$ & $-9.3^{+2.1}_{-2.2}$ & $3.94^{+1.93}_{-0.24}$ & $2673^{+139}_{-111}$ & $28.8^{+20.7}_{-10.6}$ \\
STORM~061 & $-1.14^{+0.59}_{-0.58}$ & $3.0^{+4.3}_{-3.0}$ & $-6.1^{+3.8}_{-4.8}$ & $10.03^{+2.36}_{-3.84}$ & $2943^{+104}_{-115}$ & $108.7^{+38.5}_{-55.2}$ \\
STORM~062 & $-2.12^{+0.64}_{-0.76}$ & $5.1^{+3.4}_{-5.1}$ & $-3.4^{+1.2}_{-4.7}$ & $4.07^{+1.30}_{-1.63}$ & $2653^{+134}_{-318}$ & $26.1^{+17.7}_{-16.2}$ \\
STORM~063 & $-2.61^{+0.58}_{-0.69}$ & $12.2^{+6.7}_{-12.2}$ & $-6.6^{+4.0}_{-3.9}$ & $2.72^{+0.87}_{-0.63}$ & $2437^{+154}_{-363}$ & $12.5^{+8.1}_{-6.1}$ \\
STORM~064 & $-1.76^{+0.81}_{-0.60}$ & $4.6^{+4.4}_{-4.6}$ & $-3.0^{+0.3}_{-1.2}$ & $5.49^{+4.77}_{-2.09}$ & $2793^{+156}_{-242}$ & $45.1^{+66.7}_{-26.7}$ \\
STORM~065 & $-1.85^{+0.69}_{-0.35}$ & $3.0^{+3.9}_{-3.0}$ & $-3.0^{+2.4}_{-1.5}$ & $5.06^{+1.56}_{-1.23}$ & $2748^{+104}_{-125}$ & $39.4^{+20.3}_{-16.2}$ \\
STORM~066 & $-2.01^{+0.41}_{-0.51}$ & $3.0^{+2.0}_{-3.0}$ & $-2.7^{+0.5}_{-1.0}$ & $4.36^{+0.39}_{-1.22}$ & $2613^{+137}_{-113}$ & $23.6^{+13.6}_{-8.1}$ \\
STORM~067 & $-2.21^{+0.18}_{-0.09}$ & $1.1^{+1.1}_{-1.1}$ & $-9.8^{+1.6}_{-1.5}$ & $3.77^{+0.37}_{-0.25}$ & $2616^{+63}_{-66}$ & $22.6^{+6.6}_{-5.4}$ \\
STORM~068 & $-1.79^{+0.63}_{-0.30}$ & $5.0^{+8.8}_{-5.0}$ & $-9.0^{+2.6}_{-2.1}$ & $5.35^{+2.55}_{-1.12}$ & $2786^{+110}_{-116}$ & $43.5^{+33.0}_{-15.6}$ \\
STORM~069 & $-1.19^{+0.48}_{-0.51}$ & $3.9^{+2.5}_{-3.9}$ & $-3.3^{+0.5}_{-0.5}$ & $9.62^{+1.98}_{-3.74}$ & $2927^{+82}_{-115}$ & $101.4^{+31.3}_{-51.8}$ \\
STORM~070 & $-1.50^{+0.76}_{-0.77}$ & $8.1^{+3.5}_{-8.1}$ & $-7.4^{+4.0}_{-3.3}$ & $7.05^{+1.12}_{-3.25}$ & $2828^{+69}_{-208}$ & $65.9^{+13.9}_{-42.9}$ \\
STORM~071 & $-2.04^{+0.17}_{-0.35}$ & $2.9^{+1.1}_{-2.9}$ & $-4.7^{+0.3}_{-0.2}$ & $4.22^{+0.38}_{-0.94}$ & $2605^{+134}_{-79}$ & $23.6^{+12.3}_{-6.6}$ \\
STORM~072 & $-1.95^{+0.48}_{-0.42}$ & $3.0^{+2.8}_{-3.0}$ & $-7.8^{+3.1}_{-3.1}$ & $4.67^{+2.10}_{-1.35}$ & $2722^{+138}_{-188}$ & $33.3^{+28.6}_{-15.9}$ \\
STORM~074 & $-1.74^{+0.44}_{-1.02}$ & $14.8^{+2.8}_{-14.8}$ & $-4.4^{+0.8}_{-0.3}$ & $5.61^{+1.55}_{-3.14}$ & $2763^{+115}_{-409}$ & $46.6^{+20.9}_{-36.3}$ \\
STORM~075 & $-2.92^{+0.73}_{-0.17}$ & $5.5^{+13.9}_{-5.5}$ & $-6.2^{+1.6}_{-5.3}$ & $2.27^{+1.34}_{-0.14}$ & $2225^{+371}_{-117}$ & $9.5^{+11.4}_{-3.8}$ \\
STORM~076 & $-3.43^{+0.40}_{-0.39}$ & $4.4^{+3.3}_{-4.4}$ & $-3.9^{+1.3}_{-0.3}$ & $1.79^{+0.16}_{-0.07}$ & $1792^{+78}_{-251}$ & $4.3^{+2.0}_{-1.3}$ \\
STORM~078 & $-4.22^{+0.78}_{-0.11}$ & $1.1^{+4.0}_{-1.1}$ & $-4.1^{+0.7}_{-0.2}$ & $1.71^{+0.09}_{-0.17}$ & $1250^{+447}_{-53}$ & $2.5^{+1.2}_{-1.2}$ \\
STORM~079 & $-2.64^{+0.31}_{-0.79}$ & $7.5^{+1.9}_{-7.5}$ & $-4.1^{+0.2}_{-0.3}$ & $2.64^{+0.21}_{-0.75}$ & $2410^{+48}_{-574}$ & $9.8^{+6.2}_{-5.3}$ \\
STORM~080 & $-2.86^{+0.30}_{-0.19}$ & $2.6^{+3.7}_{-2.6}$ & $-5.0^{+2.4}_{-5.4}$ & $2.33^{+0.22}_{-0.18}$ & $2269^{+129}_{-133}$ & $8.8^{+3.6}_{-2.6}$ \\
STORM~081 & $-2.75^{+0.69}_{-0.15}$ & $3.3^{+8.9}_{-3.3}$ & $-4.4^{+0.3}_{-0.1}$ & $2.47^{+0.35}_{-0.16}$ & $2354^{+98}_{-97}$ & $10.2^{+4.1}_{-2.9}$ \\
STORM~083 & $-1.72^{+0.15}_{-0.64}$ & $12.7^{+1.6}_{-12.7}$ & $-9.0^{+2.0}_{-2.3}$ & $5.72^{+0.49}_{-2.36}$ & $2737^{+92}_{-195}$ & $43.3^{+10.3}_{-25.5}$ \\
STORM~084 & $-2.40^{+0.33}_{-0.17}$ & $2.1^{+3.2}_{-2.1}$ & $-4.0^{+0.3}_{-0.4}$ & $3.22^{+0.38}_{-0.36}$ & $2513^{+82}_{-56}$ & $16.2^{+6.6}_{-3.7}$ \\
STORM~085 & $-2.86^{+0.46}_{-0.83}$ & $11.3^{+4.2}_{-11.3}$ & $-8.7^{+5.2}_{-2.5}$ & $2.34^{+0.52}_{-0.56}$ & $2273^{+186}_{-606}$ & $8.8^{+4.7}_{-5.3}$ \\
STORM~086 & $-2.70^{+0.08}_{-2.18}$ & $0.4^{+18.4}_{-0.4}$ & $-4.6^{+0.5}_{-6.0}$ & $2.51^{+0.19}_{-0.89}$ & $2338^{+98}_{-1045}$ & $8.2^{+6.8}_{-6.2}$ \\
STORM~087 & $-2.32^{+0.43}_{-0.83}$ & $9.3^{+2.4}_{-9.3}$ & $-7.2^{+3.7}_{-3.2}$ & $3.44^{+0.31}_{-1.26}$ & $2549^{+83}_{-388}$ & $17.1^{+8.5}_{-9.9}$ \\
STORM~121 & $-1.26^{+0.19}_{-0.81}$ & $4.5^{+0.9}_{-4.5}$ & $-7.8^{+2.4}_{-3.2}$ & $8.88^{+0.58}_{-4.56}$ & $2836^{+97}_{-154}$ & $81.1^{+12.7}_{-52.2}$ \\
STORM~123 & $-1.74^{+0.92}_{-0.24}$ & $2.6^{+6.3}_{-2.6}$ & $-4.5^{+1.5}_{-6.4}$ & $5.59^{+5.56}_{-0.90}$ & $2798^{+185}_{-106}$ & $46.3^{+79.3}_{-12.6}$ \\
STORM~129 & $-1.89^{+0.06}_{-0.04}$ & $0.4^{+0.5}_{-0.4}$ & $-7.9^{+4.4}_{-3.1}$ & $4.92^{+0.44}_{-0.16}$ & $2748^{+39}_{-107}$ & $37.2^{+5.5}_{-9.7}$ \\
STORM~187 & $-1.77^{+0.76}_{-0.81}$ & $7.5^{+6.5}_{-7.5}$ & $-7.0^{+3.9}_{-3.3}$ & $5.43^{+4.33}_{-2.63}$ & $2790^{+146}_{-340}$ & $44.4^{+60.4}_{-31.3}$ \\
STORM~194 & $-2.11^{+0.69}_{-0.77}$ & $10.0^{+8.8}_{-10.0}$ & $-8.4^{+4.9}_{-2.7}$ & $4.10^{+1.94}_{-0.93}$ & $2656^{+164}_{-153}$ & $26.4^{+25.1}_{-10.7}$ \\
STORM~196 & $-1.46^{+0.66}_{-0.72}$ & $6.3^{+3.0}_{-6.3}$ & $-3.3^{+2.7}_{-7.1}$ & $7.29^{+4.66}_{-3.39}$ & $2884^{+136}_{-252}$ & $69.1^{+69.6}_{-45.0}$ \\
STORM~197 & $-1.72^{+0.43}_{-0.70}$ & $9.8^{+3.6}_{-9.8}$ & $-4.2^{+0.9}_{-6.9}$ & $5.72^{+0.43}_{-2.49}$ & $2715^{+114}_{-198}$ & $39.0^{+13.4}_{-22.6}$ \\
STORM~198 & $-2.98^{+0.17}_{-0.10}$ & $1.1^{+1.7}_{-1.1}$ & $-8.1^{+2.0}_{-2.5}$ & $2.21^{+0.11}_{-0.12}$ & $2180^{+62}_{-51}$ & $7.5^{+3.1}_{-2.3}$ \\
STORM~199 & $-2.70^{+0.11}_{-0.18}$ & $2.4^{+3.3}_{-2.4}$ & $-9.6^{+2.5}_{-1.9}$ & $2.53^{+0.16}_{-0.16}$ & $2360^{+76}_{-68}$ & $10.9^{+4.1}_{-3.1}$ \\
STORM~201 & $-2.13^{+0.23}_{-0.46}$ & $2.2^{+8.6}_{-2.2}$ & $-8.8^{+3.7}_{-2.1}$ & $3.94^{+0.30}_{-0.36}$ & $2646^{+63}_{-76}$ & $25.5^{+6.2}_{-6.5}$ \\
STORM~215 & $-3.03^{+1.57}_{-1.59}$ & $15.5^{+4.5}_{-15.5}$ & $-9.4^{+5.3}_{-1.8}$ & $2.16^{+4.98}_{-0.53}$ & $2139^{+738}_{-795}$ & $7.0^{+60.1}_{-4.8}$ \\
STORM~222 & $-3.05^{+0.09}_{-0.08}$ & $0.3^{+0.8}_{-0.3}$ & $-2.1^{+0.1}_{-0.3}$ & $2.15^{+0.09}_{-0.12}$ & $2127^{+59}_{-45}$ & $6.9^{+2.9}_{-2.1}$ \\
STORM~241 & $-1.36^{+0.26}_{-0.60}$ & $3.0^{+1.2}_{-3.0}$ & $-7.4^{+2.6}_{-3.6}$ & $8.05^{+1.57}_{-3.36}$ & $2856^{+71}_{-131}$ & $78.3^{+23.1}_{-44.6}$ \\
STORM~243 & $-1.58^{+0.16}_{-0.43}$ & $3.0^{+1.0}_{-3.0}$ & $-4.4^{+0.3}_{-0.2}$ & $6.51^{+0.46}_{-2.03}$ & $2753^{+113}_{-50}$ & $48.0^{+14.6}_{-17.3}$ \\
STORM~244 & $-1.50^{+0.56}_{-0.91}$ & $5.1^{+2.1}_{-5.1}$ & $-2.9^{+0.5}_{-5.5}$ & $6.99^{+3.65}_{-3.80}$ & $2871^{+90}_{-362}$ & $65.1^{+52.5}_{-49.1}$ \\
STORM~246 & $-2.20^{+0.26}_{-0.54}$ & $4.1^{+1.4}_{-4.1}$ & $-4.1^{+0.2}_{-0.3}$ & $3.80^{+0.47}_{-1.30}$ & $2591^{+92}_{-220}$ & $20.7^{+8.9}_{-10.1}$ \\
STORM~248 & $-3.44^{+0.31}_{-0.38}$ & $6.1^{+3.5}_{-6.1}$ & $-6.7^{+1.7}_{-4.1}$ & $1.84^{+0.11}_{-0.12}$ & $1818^{+81}_{-280}$ & $4.3^{+2.0}_{-1.3}$ \\
STORM~249 & $-1.78^{+0.20}_{-0.76}$ & $7.5^{+1.4}_{-7.5}$ & $-4.4^{+1.6}_{-0.3}$ & $5.31^{+0.57}_{-2.42}$ & $2675^{+139}_{-213}$ & $32.6^{+16.3}_{-18.9}$ \\
STORM~253 & $-2.57^{+0.18}_{-0.09}$ & $0.6^{+1.9}_{-0.6}$ & $-2.4^{+0.2}_{-0.2}$ & $2.81^{+0.17}_{-0.20}$ & $2451^{+52}_{-49}$ & $13.1^{+4.8}_{-3.6}$ \\
STORM~256 & $-2.04^{+0.58}_{-0.82}$ & $5.8^{+1.9}_{-5.8}$ & $-7.3^{+4.5}_{-3.4}$ & $4.34^{+1.55}_{-1.99}$ & $2685^{+128}_{-408}$ & $29.1^{+20.7}_{-20.2}$ \\
STORM~264 & $-2.34^{+0.53}_{-0.18}$ & $2.4^{+5.4}_{-2.4}$ & $-4.2^{+0.3}_{-0.3}$ & $3.37^{+1.10}_{-0.38}$ & $2550^{+152}_{-72}$ & $20.0^{+10.7}_{-6.1}$ \\
STORM~265 & $-2.52^{+0.25}_{-0.05}$ & $0.5^{+2.0}_{-0.5}$ & $-7.3^{+3.0}_{-2.9}$ & $2.96^{+0.28}_{-0.16}$ & $2497^{+39}_{-65}$ & $14.0^{+5.4}_{-3.7}$ \\
STORM~269 & $-1.93^{+0.09}_{-0.44}$ & $3.2^{+0.6}_{-3.2}$ & $-4.8^{+0.2}_{-0.4}$ & $4.57^{+0.54}_{-1.25}$ & $2628^{+145}_{-93}$ & $25.8^{+14.6}_{-8.3}$ \\
STORM~273 & $-3.00^{+0.28}_{-0.35}$ & $7.3^{+4.2}_{-7.3}$ & $-3.5^{+1.4}_{-3.4}$ & $2.19^{+0.15}_{-0.26}$ & $2165^{+108}_{-264}$ & $7.0^{+3.3}_{-2.1}$ \\
STORM~279 & $-2.31^{+0.12}_{-0.06}$ & $0.9^{+1.7}_{-0.9}$ & $-3.7^{+0.4}_{-0.5}$ & $3.42^{+0.19}_{-0.12}$ & $2563^{+70}_{-43}$ & $19.0^{+6.8}_{-4.3}$ \\
STORM~280 & $-1.97^{+0.18}_{-0.75}$ & $6.4^{+1.1}_{-6.4}$ & $-4.1^{+0.2}_{-0.2}$ & $4.57^{+0.35}_{-2.05}$ & $2629^{+132}_{-248}$ & $25.9^{+12.8}_{-15.1}$ \\
STORM~298 & $-1.39^{+0.18}_{-0.19}$ & $1.7^{+1.4}_{-1.7}$ & $-6.0^{+2.9}_{-4.3}$ & $7.79^{+0.46}_{-1.13}$ & $2873^{+43}_{-62}$ & $71.6^{+8.9}_{-11.4}$ \\
\enddata
\end{deluxetable*}

}

\bibliography{main}{}
\bibliographystyle{aasjournalv7}
\end{document}